\documentclass{article}

\usepackage{graphicx}
\usepackage{newtxtext}
\usepackage{newtxmath}
\usepackage{natbib}
\usepackage{hyperref}
\hypersetup{
    colorlinks = true,
    urlcolor   = blue,
    citecolor  = black,
}
\newcommand{\RomanNumeralCaps}[1]

\usepackage{amsmath}                 
\DeclareMathAlphabet{\pazocal}{OMS}{zplm}{m}{n}
\newcommand{\thalf}{{1}/{2}}

\newcommand{\be}{\begin{equation}}
\newcommand{\ee}{\end{equation}}
\newcommand{\bea}{\begin{eqnarray}}
\newcommand{\eea}{\end{eqnarray}}
\newcommand{\tn}{\textnormal}
\newcommand{\tthird}{\textstyle{\frac{1}{3}} \displaystyle }

\newcommand{\tfourth}{\textstyle{\frac{1}{4}} \displaystyle }

\usepackage{xcolor}

\title{The Batchelor sleeve problem\\ from low to high Reynolds number}

\author{E. Dormy\footnote{Abraham de Moivre International Research Laboratory
    (CNRS - Imperial College London), Department of Mathematics, Imperial
    College London, London SW7 2AZ, UK}
 \and H.K. Moffatt\footnote{Department of Applied Mathematics and Theoretical
  Physics, Wilberforce Road,\\ Cambridge CB3 0WA, UK}}

\begin{document}

\maketitle


\begin{abstract}
A prototype `sleeve' problem illustrating the high-Reynolds-number applicability of the Prandtl-Batchelor theorem is investigated analytically and numerically. \, Starting from known results  in the low-Re limit, the effect of increasing Re up to O($10^4$) is demonstrated. The limiting half-space problem is also investigated.  At low Re, a new type of boundary singularity with purely radial streamlines  is identified; in this `squirming' situation, the integrated tangential stress on the boundary is zero.  At high Re, a boundary layer of Blasius type develops on the moving sleeve and evolves downstream to a jet that has some features in common with the `Glauert wall jet'.

{\bf keywords:} \
 Prandtl-Batchelor theorem;  boundary singularities; squirmer; wall jet
\end{abstract}

\section{Introduction\label{Introduction}}
\begin{figure}
\begin{center}  
  \includegraphics*[width=0.25 \textwidth,  trim=0mm 0mm 0mm 0mm]{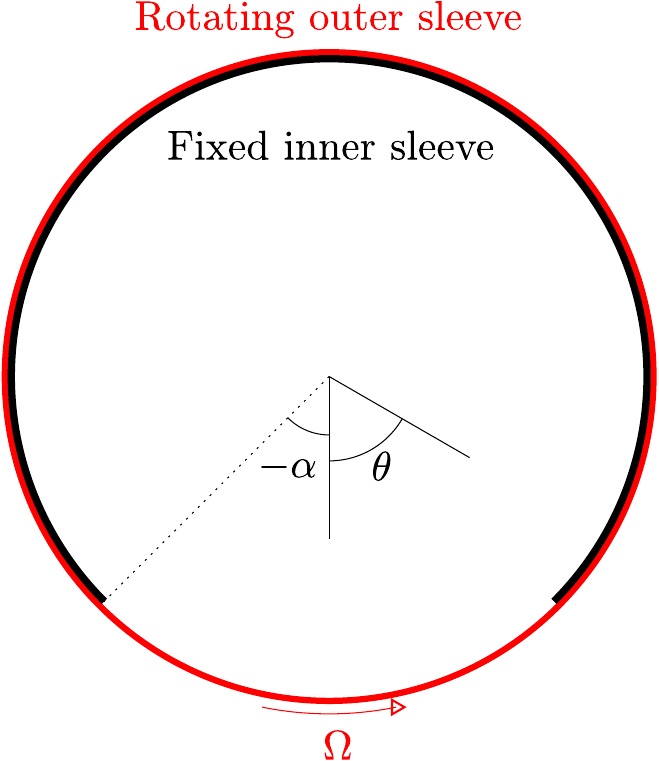}\qquad
  \hskip 8mm
\raisebox{4.5mm}{\includegraphics*[width=0.25 \textwidth,  trim=0mm 0mm 0mm 0mm]{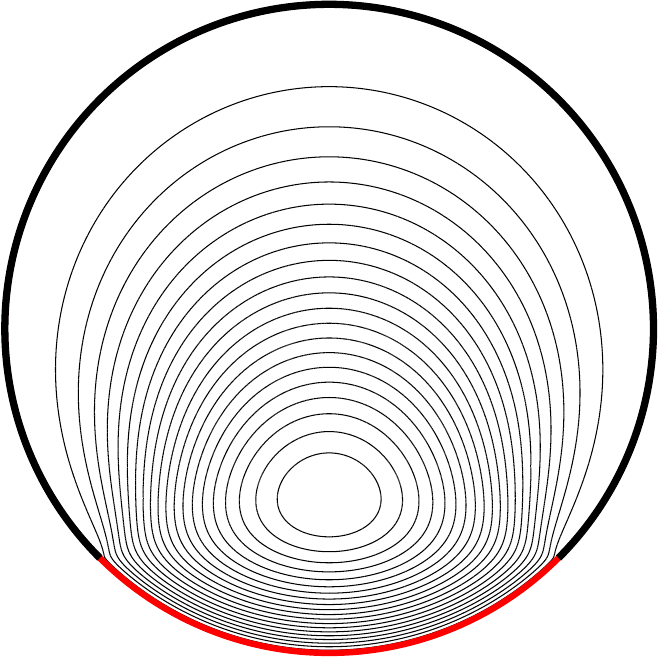}} \\ 
(a) \hskip 4.8 cm(b)
\end{center}
\vskip -1mm
\caption{(a) Sleeve geometry as conceived by Batchelor (1956); the cylinder $r=a$ (red) rotates around a fixed inner sleeve  (black) occupying the sector $\alpha<|\theta| < \pi$; (b) corresponding Stokes-flow streamlines $\psi(r,\theta)=$ cst.~with $\alpha=\pi/4$, where $\psi$ is given by (\ref{streamlines1}) . }
\label{Sleeve_geom}
\end{figure}

The Batchelor sleeve problem (Batchelor 1956) is illustrated in Figure \ref{Sleeve_geom}(a):  viscous incompressible fluid of density $\rho$,  viscosity $\mu$ and kinematic viscosity $\nu=\mu/\rho$, is contained in the cylindrical domain $r\!<\!a$. The bounding cylinder $r\!=\!a$ (red) rotates with angular velocity $\Omega$.  A  fixed `sleeve' (black) is fitted just inside this cylinder, occupying the arc $\alpha<|\theta| < \pi$ where $0<\alpha<\pi$; [we may then equally talk of the moving sleeve (red) in the sector $|\theta| < \alpha $]. The problem is to determine the resulting steady flow when the Reynolds number $\tn{Re}=\Omega a^2/\nu$ is very large.  This is a prototype problem devised to illustrate the `Prandtl-Batchelor theorem' (\citealt{P05}, \citealt{B56}), which asserts that, for any two-dimensional flow, when Re $\gg 1$, the vorticity must be uniform in any region of closed streamlines  sufficiently far from fluid boundaries.

The same problem may be posed at any Reynolds number, and it is of  interest to see how the flow develops as Re increases from small to large values, and how the situation described by Batchelor is approached in the limit. This is 
the primary purpose of the present paper. In \S\ref{Sec_Stokes}, we first reformulate   the exact Stokes solution (\citealt{B66}) for arbitrary $\alpha$ when $\tn{Re}\ll 1$.  In \S\ref{Sec_increasing_Re}, we then show that, as predicted by Batchelor, for $\tn{Re}\gg 1$ a `core' of uniform angular velocity  $\Omega_{1} = \Omega(\alpha/\pi)^{1/2}$ develops inside a boundary layer on the inner surface of the cylinder. The limiting situation when $\alpha\rightarrow 0$ with $\Omega\sim\alpha^{-1}$ (i.e.~tangential point forcing at the boundary) is also considered.

In \S\ref{Sec_half-space}, we  treat the limiting situation when the radius $a\rightarrow\infty$, with $\Omega\, a\, (=\!U_{0})$ and $ \alpha a \,(=b)$ kept constant. This becomes a `half-space' problem, the flow being forced by a moving sleeve of width $2b$ on the boundary. Again, the exact Stokes flow is determined; this is generalised in \S\ref{half_arbitrary_U} to an arbitrary `squirming' velocity $U(x)$ on the boundary, and it is shown that the integrated tangential stress on the boundary vanishes when $U(x)=U(-x)$.   In \S\ref{semi-circular},  the behaviour as $\tn{Re}=2bU_{0}/\nu$ increases is explored numerically, the fluid domain being closed by a large semi-circle $\{r=R_{0}\gg b,\, 0<\theta<\pi\}$ on which a zero tangential stress condition is imposed.  For $\tn{Re}\gg 1$, we show that a Blasius-type boundary layer develops on the moving sleeve, and  evolves on the downstream no-slip boundary to a wall jet comparable to that discovered by \cite{G56}. The presence of the outer semi-circular boundary causes separation and re-attachment of the primary driven eddy, even when $0<\tn{Re}<1$. 

\section {Stokes flow for the Batchelor problem}\label{Sec_Stokes}
 With streamfunction $\psi(r,\theta)$ for the Batchelor sleeve problem as defined in figure \ref{Sleeve_geom}(a),  the velocity components are $u_{r}=r^{-1}\partial\psi/\partial\theta,\, u_{\theta}=-\partial\psi/\partial r$, and the imposed tangential velocity on $r=a$ is effectively
$u_{\theta}(a,\theta)  = \Omega a$ for $ |\theta|<\alpha$ and $u_{\theta}(a,\theta)$  =   0  for $\alpha<|\theta|< \pi$.

In the Stokes limit, Re $= \Omega\, a^2/\nu\ll 1$, $\psi$ satisfies the biharmonic equation $\nabla^{4}\psi = 0$ and boundary conditions (i) that the velocity is finite at $r=0$, and (ii) that
\be
\psi=0 \quad\tn{and}\quad\partial\psi/\partial r=-u_{\theta}(a,\theta)\quad\textnormal{on}\quad r=a\,.
\ee 
Defining the Fourier (cosine) series
$\psi(r,\theta)= \thalf a_{0}(r) +\sum_{n=1}^{\infty} a_{n}(r) \cos n\theta$,
it is not difficult to show that, under these conditions,
$ a_{n}(r) =A_{n}(r^2 -a^2)(r/a)^{n}$,
where the coefficients $A_{n}\, (n=0,1,2,\dots)$ are constants. We then have 
\be
u_{\theta}(r,\theta) =-A_{0}r -a \sum_{n=1}^{\infty}A_{n}[(n+2)(r/a)^{n+1}-n (r/a)^{n-1}]\cos{n\theta}\,,
\ee
so that $u_{\theta}(a,\theta) = -A_{0}a - 2a\sum_{n=1}^{\infty}A_{n}\cos{n\theta}$. Multiplying by $\cos{n\theta}$ and integrating from $\theta=0$ to $\pi$, we then have immediately $A_{0}=-\Omega\alpha/\pi$ and $A_{n}=-(\Omega/n\pi) \sin{n\alpha}$ for  $n \geq 1$, giving 
\be
\psi(r,\theta)=-\frac{\Omega}{2\pi}\left(r^{2}-a^2\right)\left[\alpha+2\sum_{n=1}^{\infty}n^{-1}(r/a)^{n}\sin{n\alpha}\cos{n\theta}\right]\,.
\ee
Here, the sum may be evaluated and manipulated, with the result
\be\label{streamlines1}
\psi(r,\theta)=-\frac{\Omega}{2\pi}(r^{2}-a^2)\left\{\alpha \!+\!\tan^{-1}\left[\frac{r \sin{(\theta+\alpha)}}{a\!-\!r \cos{(\theta\!+\!\alpha)}}\right]\!-\!\tan^{-1}\left[\frac{r \sin{(\theta -\alpha)}}{a\!-\!r \cos{(\theta \!-\!\alpha)}} \right] \right\}.
\ee
[A similar solution was obtained by \citealt{B66} under the assumption that the velocity departs only weakly from rigid body rotation, a restriction that obviously does not apply to the Batchelor sleeve situation considered here.] 
By way of example, figure \ref{Sleeve_geom}(b) shows  streamlines $\psi(r,\theta)=$ cst. for the particular case $\alpha=\pi/4$. Note that the mean angular velocity of the fluid is $\Omega a (\alpha/\pi)$. 

The tangential viscous stress on the boundary is given by
\be
\tau(\theta,\alpha)=-\mu\, \partial (r^{-1}\partial  \psi/\partial r)/\partial r| _{r=a}
= 2\mu\Omega\sin{\alpha}(\cos{\theta}\!-\!\cos{\alpha})^{-1}\,.
\ee
Although this stress is singular at $\theta=\pm \alpha$ where the tangential velocity is discontinuous, the total torque exerted by the boundary on the fluid is necessarily zero, since  the angular momentum of the fluid in the steady state is constant.

\subsection{The limiting situation when $\alpha\rightarrow 0$}
\begin{figure}
\centerline{
  (a)\includegraphics*[width=0.25\textwidth,  trim=0mm 0mm 0mm 0mm]{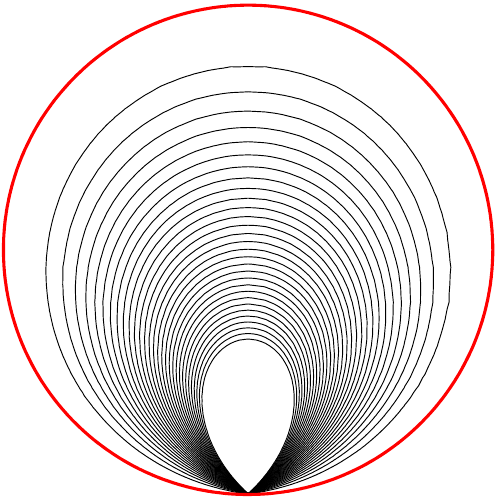} \hskip 0.8cm
  (b)\includegraphics*[width=0.25\textwidth,  trim=0mm 0mm 0mm 0mm]{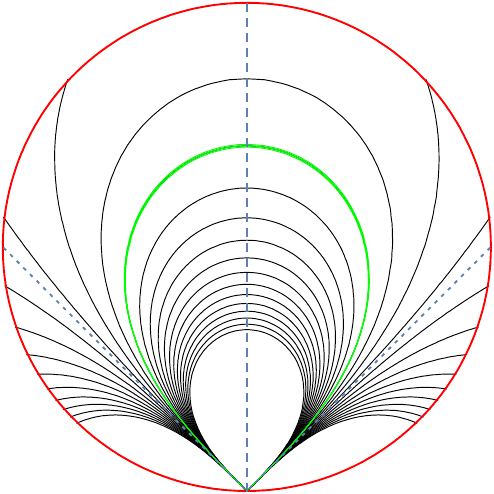}\ \hskip 1cm 
  (c)\includegraphics*[width=0.25\textwidth,  trim=0mm 0mm 0mm 0mm]{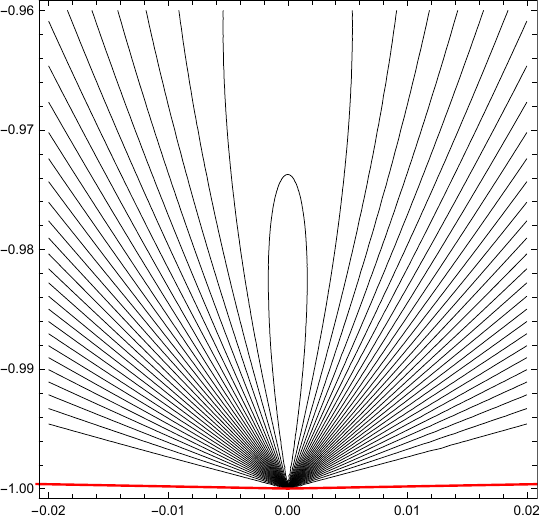}
}
\vskip -1mm
\caption{(a) Streamlines $\psi_{0}(r,\theta)=$ cst., where  $\psi_{0}$ is given by (\ref{Streamlines2}),  $(a =1, \,\Omega\alpha=1)$;  (b)
corresponding isovorticity contours, with the contour
$\omega_{0}(r,\theta)=0$ shown in green;  the curvature changes sign across
the dotted contours $y+1=\pm x$; (c) local structure of streamlines near
the singularity at $(0,-1)$, where the flow is purely radial except near
$\theta=0$.}
\label{Fig_Streamlines2}
\end{figure}
The limiting form of the streamfunction (\ref{streamlines1}) as $\alpha\rightarrow 0$ is of particular interest. In this limit,  
\be\label{Streamlines2}
\psi(r,\theta)\sim\psi_{0}(r,\theta) =\Omega\alpha\left[r^2 -a^2\right]^{2}\left[2\pi (r^2 -2\, a\, r \cos{\theta}+a^2 )\right]^{-1}\,.
\ee
 Note that the strength of the singularity is now measured by the product $\Omega\alpha$, which can be assumed constant (by increase of $\Omega$) in the limit  $\alpha\!\rightarrow \!0$. The streamlines $\psi_{0}(r,\theta)=$ cst.~are shown in figure \ref{Fig_Streamlines2}(a), and  corresponding isovorticity contours  $\omega_{0}(r,\theta)=$ cst.~in figure \ref{Fig_Streamlines2}(b). Near the singularity at $(0,-a)$ [figure \ref{Fig_Streamlines2}(c)], we may take origin at this point and  local Cartesian coordinates  $x=a \theta,\, y=a-r$; then, except in the immediate vicinity of $\theta=0$, $\psi_{0}$ takes the local asymptotic form $\psi_{0}\sim \Omega\alpha\,a^2/[8\pi (1+\theta^2)]$, with purely radial streamlines $\theta=$ cst., as evident in the figure.

\section{The effect of increasing Reynolds number} \label{Sec_increasing_Re}

Throughout this section, we adopt scaling such that $\Omega=1$ and $a=1$.  The Reynolds number is then $\tn{Re}=\nu^{-1}$.
For Re $>0$, the vorticity tends to be transported with the flow (against the restoring effect of viscous diffusion), thus breaking the symmetry about the direction $\theta=0$.  As Re increases to large values, the curves of constant vorticity (`isovorticity contours')  tend to coincide with the streamlines in a central `core' region sufficiently well inside the boundary $r=a$. The essential question to be addressed here is: how large must Re be for a core of uniform vorticity to be established, as envisaged by Batchelor (1956)?  Also, what is the structure of the boundary layer, and how long does it take when Re $\gg 1$ for the steady state to be established, starting say from the Stokes flow (\ref{streamlines1}) at time $t=0$? 
\begin{figure}
\vskip 3mm
\qquad Streamline plots $\psi=$ cst.\quad\quad\hskip 5mm Isovorticity plots
$\omega=$ cst.  \quad\quad\hskip 5mm  Scatter plots $\omega\,\,vs\,\,\psi$\\
\centerline{
(a) \includegraphics*[width=0.29\textwidth,  trim=80mm 15mm 50mm 11mm]{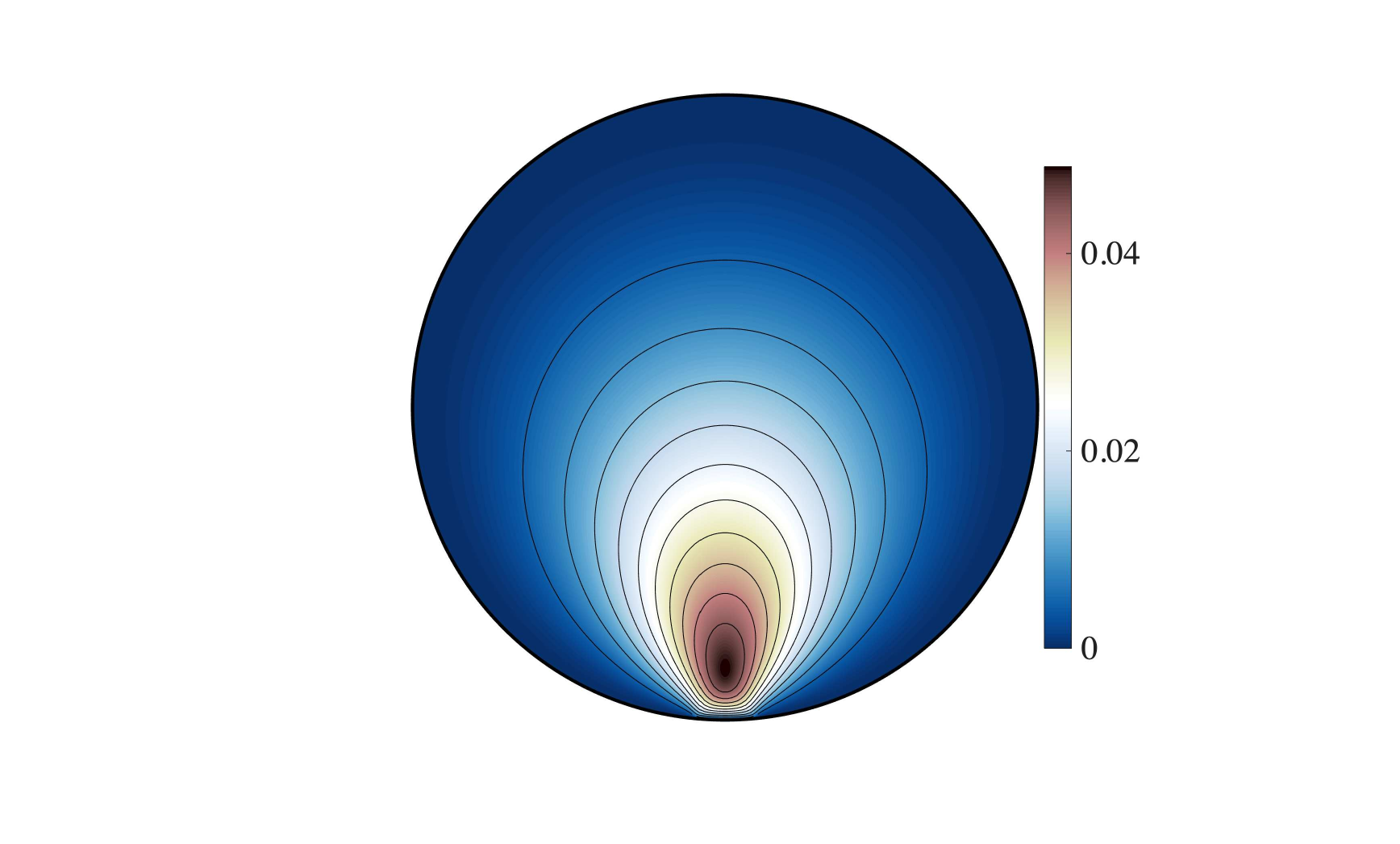}
(b) \includegraphics*[width=0.29\textwidth,  trim=80mm 15mm 50mm 11mm]{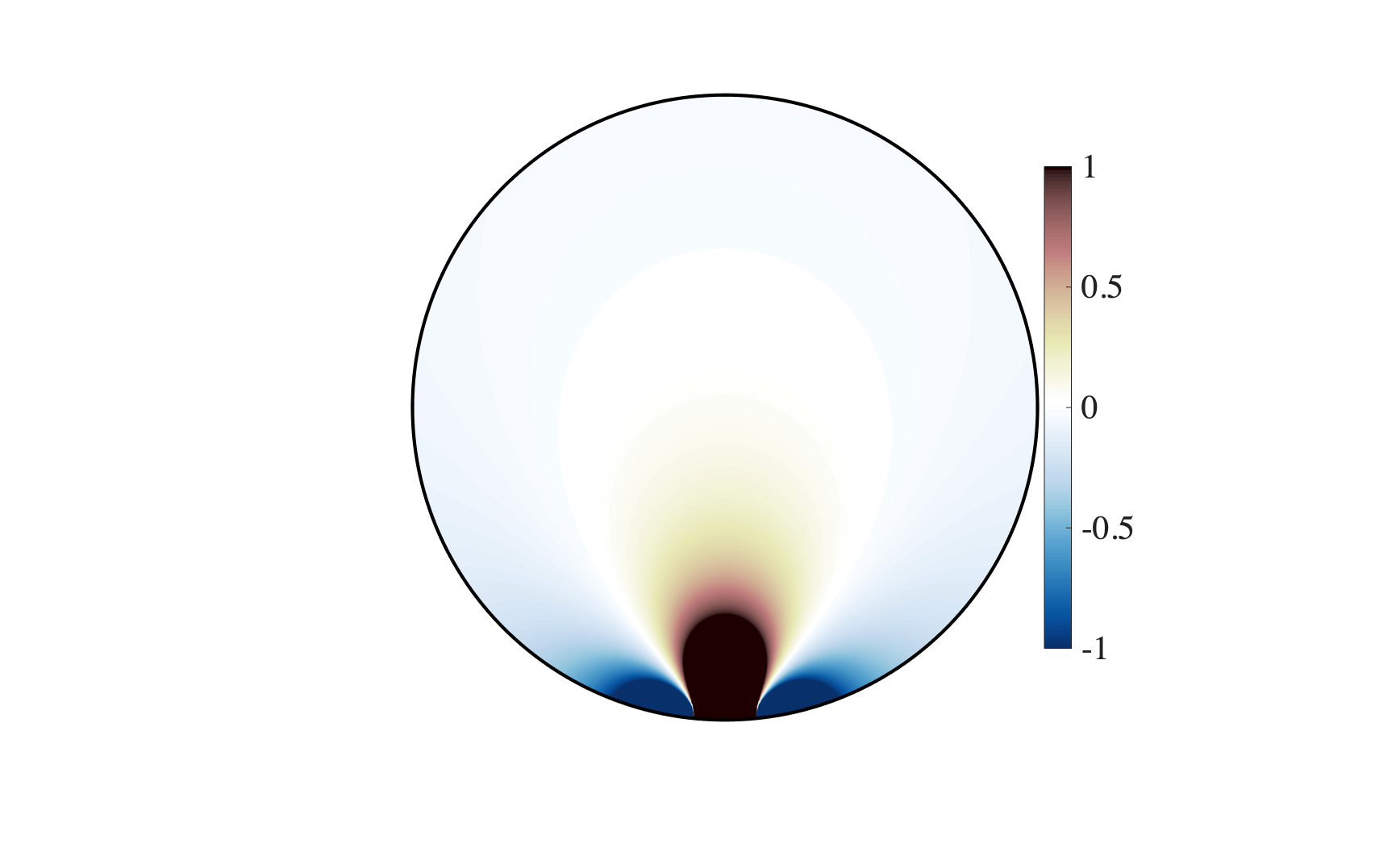}  
(c) \raisebox{1mm}{\includegraphics*[width=0.30\textwidth,  trim=0mm 0mm 0mm 0mm]{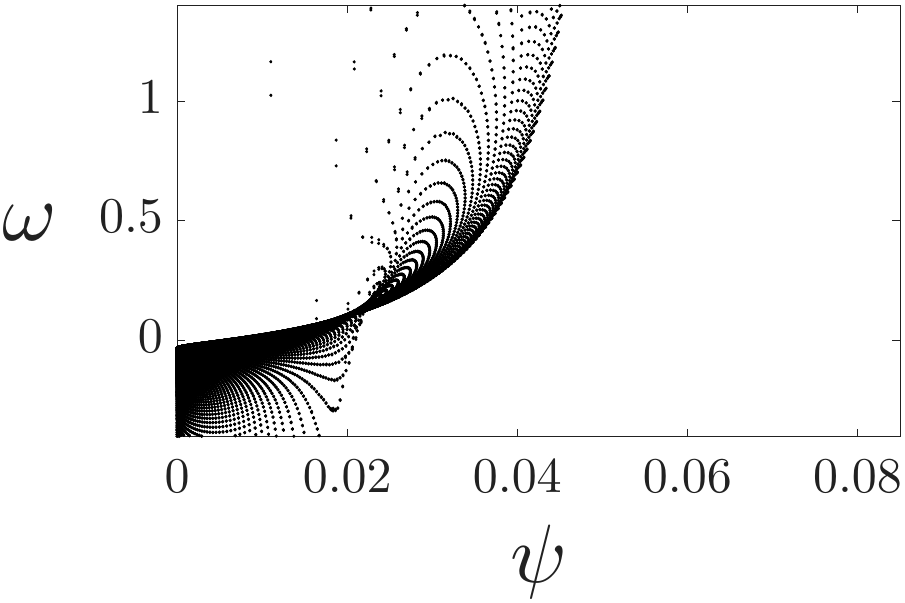}} 
}
\vskip -3.5mm
\leftline{\hskip 0.6cm Re $=0$}
\centerline{
(d) {\includegraphics*[width=0.29\textwidth,  trim=80mm 15mm 50mm 11mm]{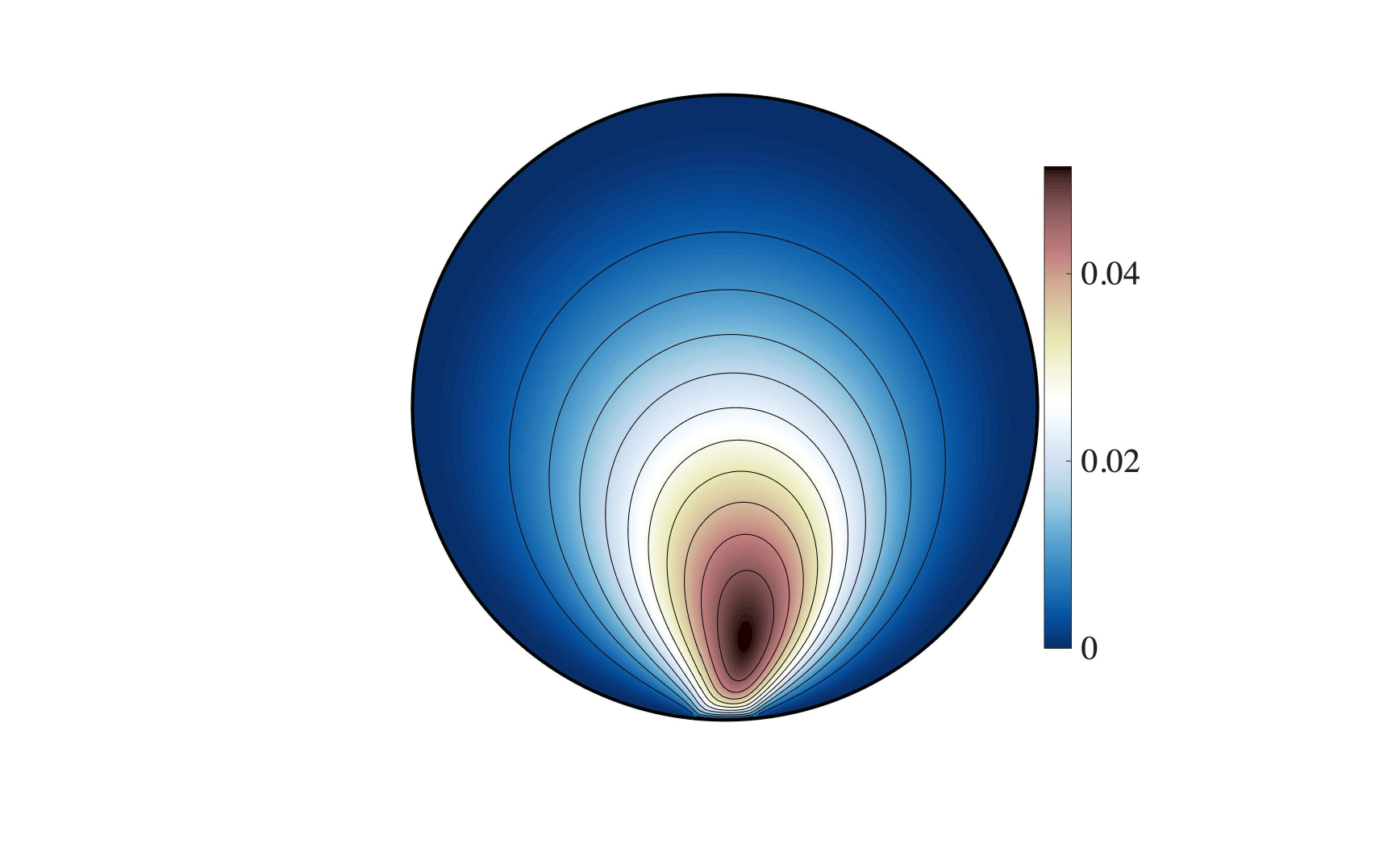}}
(e) \includegraphics*[width=0.29\textwidth,  trim=80mm 15mm 50mm 11mm]{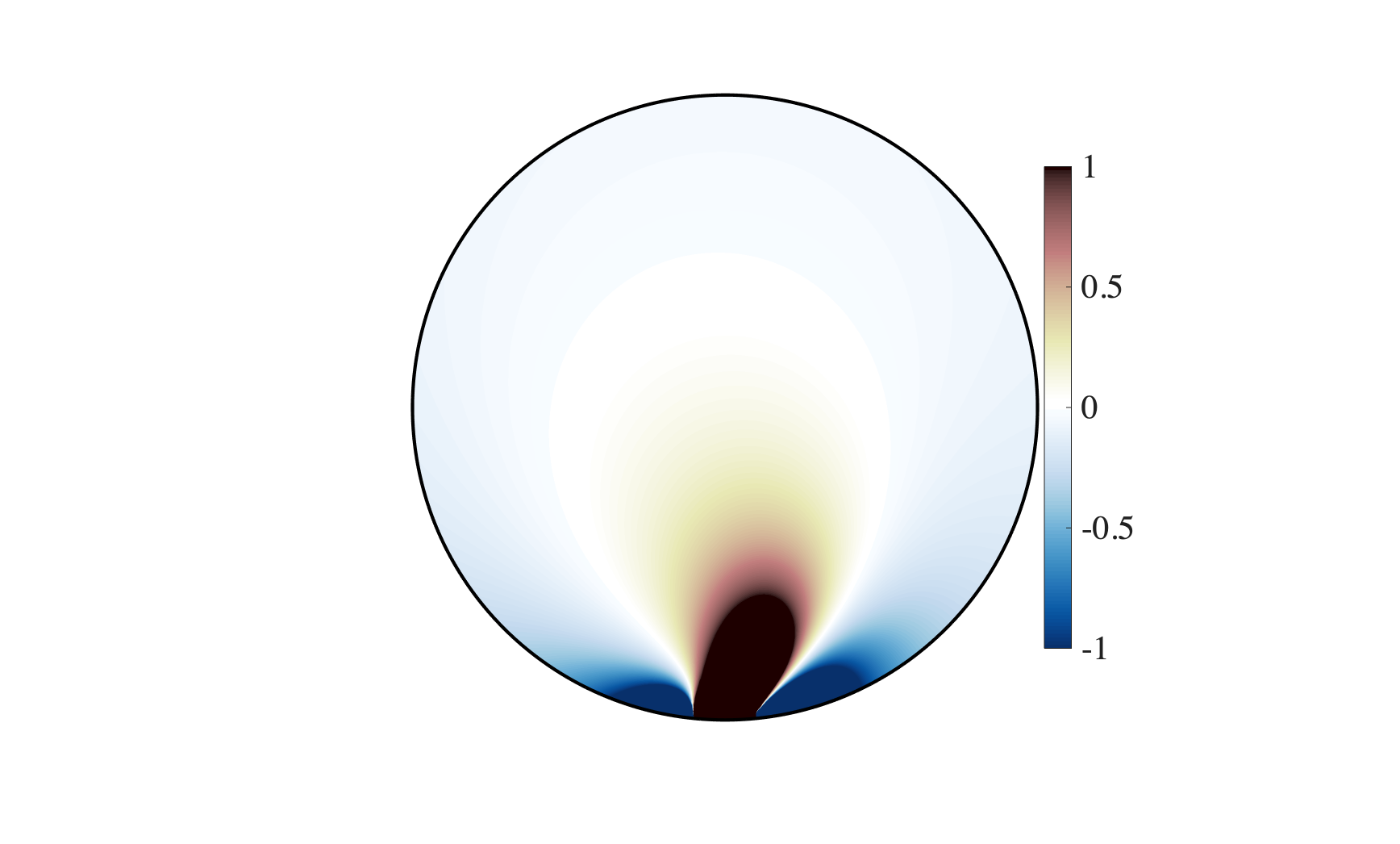}  
(f) \raisebox{1mm}{\includegraphics*[width=0.30\textwidth,  trim=0mm 0mm 0mm 0mm]{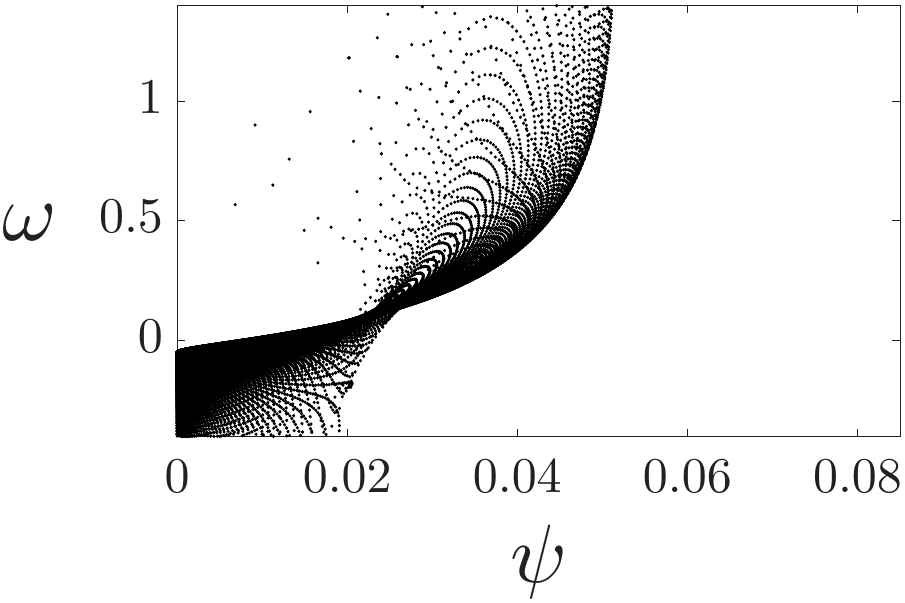}}
}
\vskip -3.5mm
\leftline{\hskip 0.6cm Re $=10^2$}
\centerline{
(g) {\includegraphics*[width=0.29\textwidth,  trim=80mm 15mm 50mm 11mm]{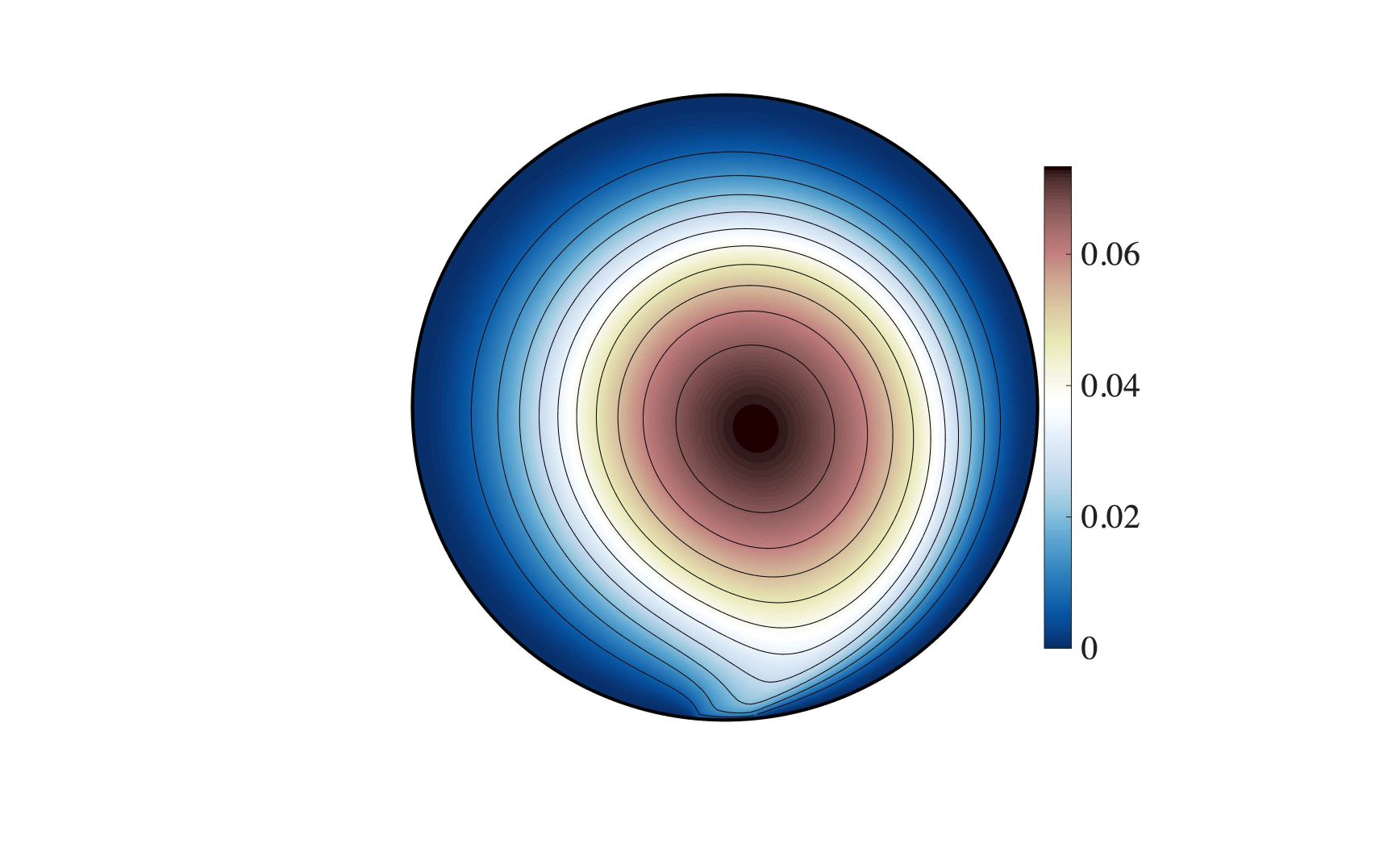}}
(h) \includegraphics*[width=0.29\textwidth,  trim=80mm 15mm 50mm 11mm]{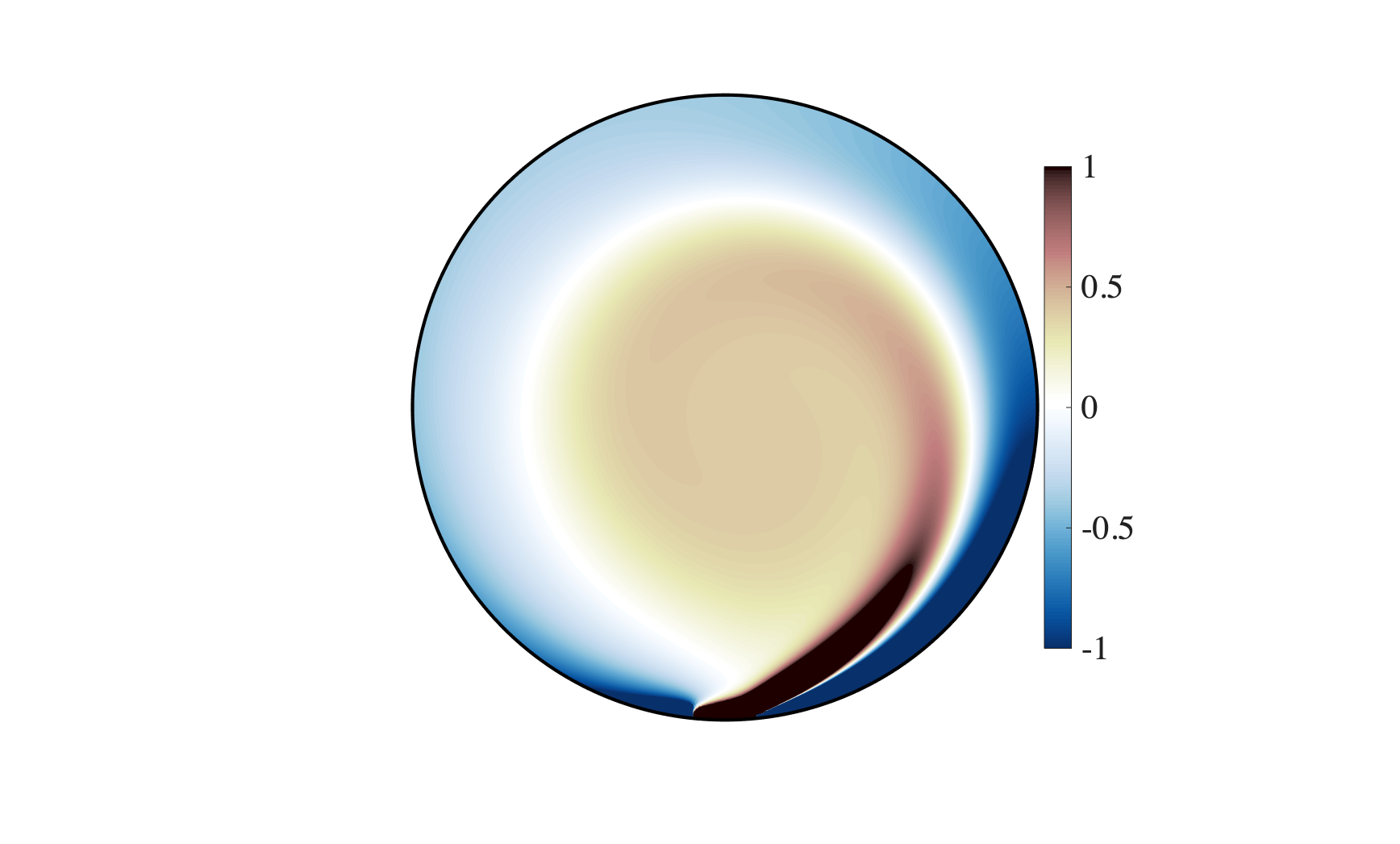}  
(i) \raisebox{1mm}{\includegraphics*[width=0.30\textwidth,  trim=0mm 0mm 0mm 0mm]{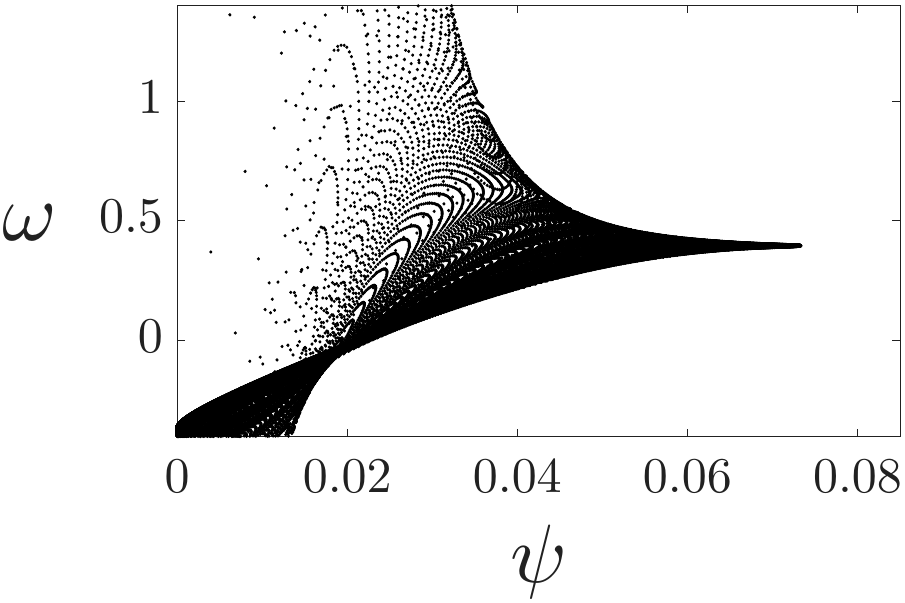}}  
}
\vskip -3.8mm
\leftline{\hskip 0.6cm Re $=10^3$}
\centerline{
(j) {\includegraphics*[width=0.29\textwidth,  trim=80mm 15mm 50mm 11mm]{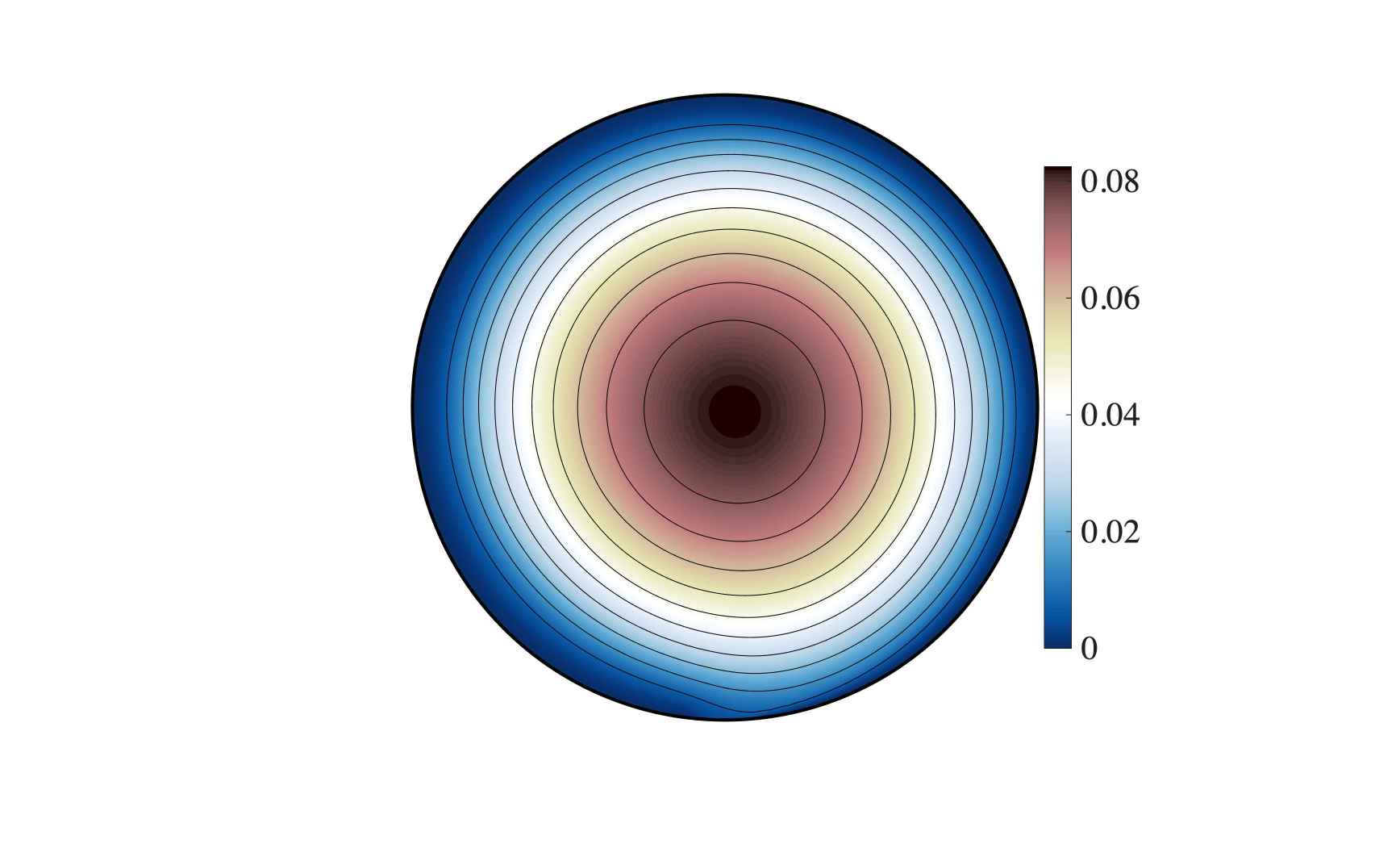}}
(k) \includegraphics*[width=0.29\textwidth,  trim=80mm 15mm 50mm 11mm]{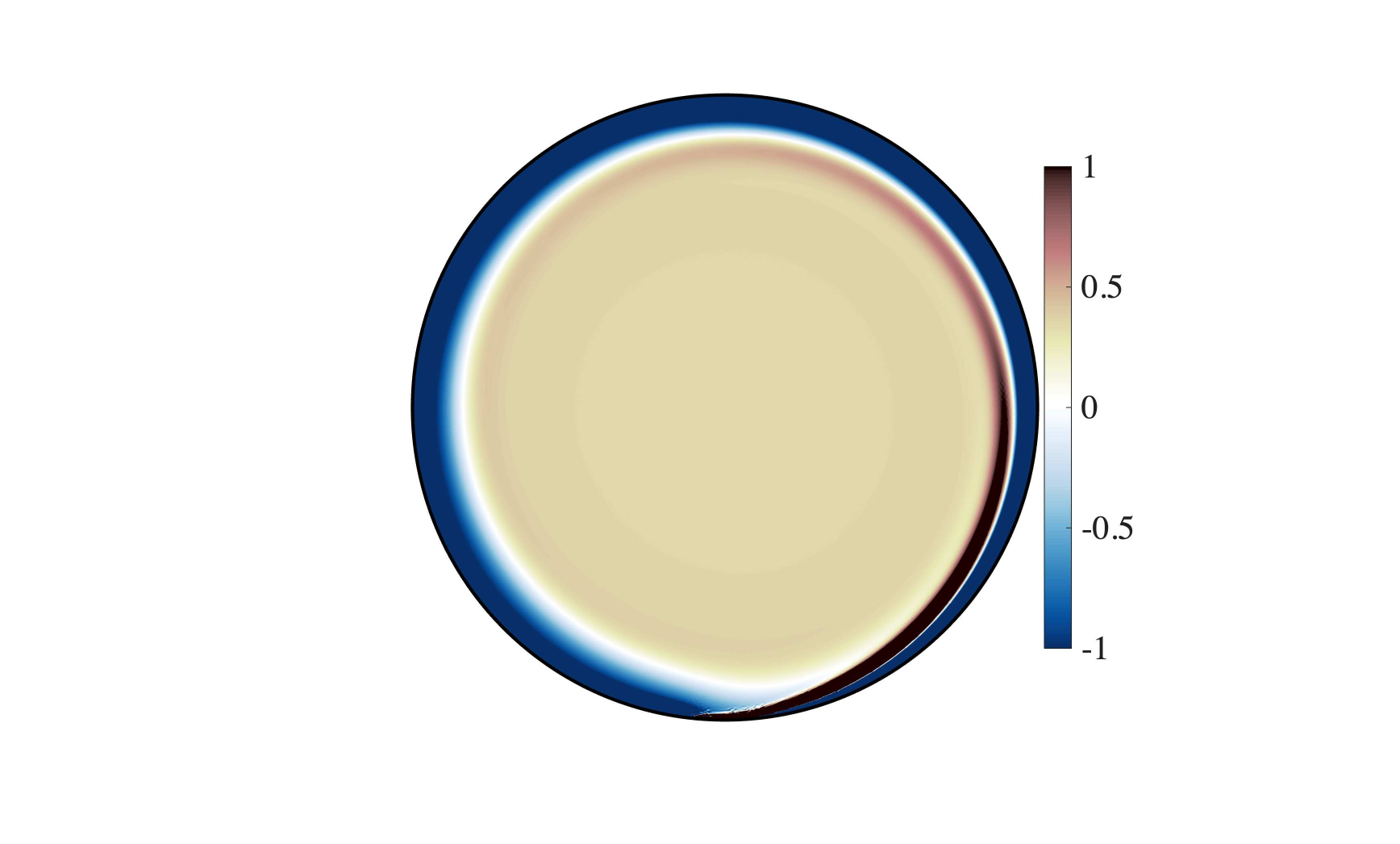}  
(l) \raisebox{1mm}{\includegraphics*[width=0.30\textwidth,  trim=0mm 0mm 0mm 0mm]{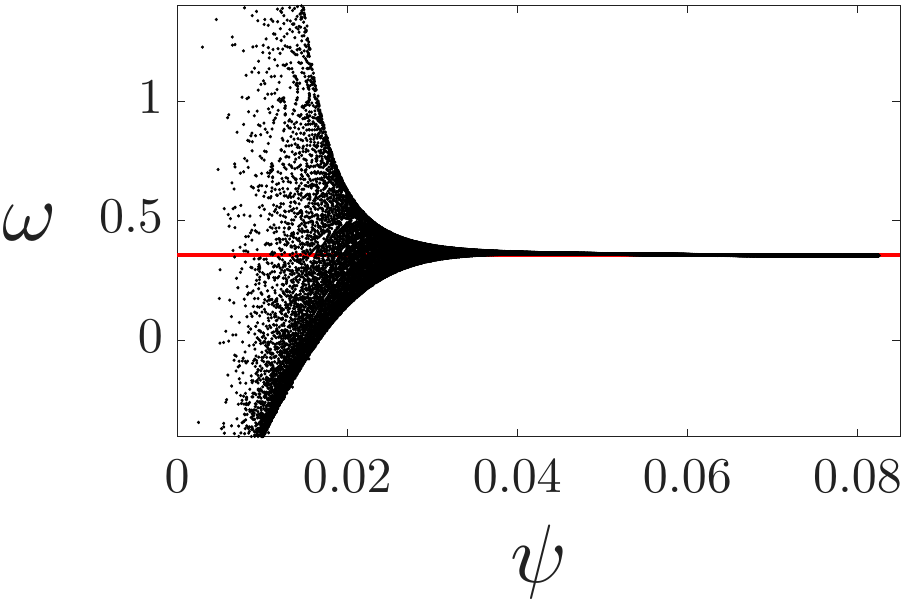}}  
}
\vskip -3.8mm
\leftline{\hskip 0.6cm Re $=10^4$}
\caption{Numerical results for $\alpha=0.1$ and Reynolds number increasing by row as indicated.  First column: streamlines, showing the manner in which these tend to circular form as Re increases; second column: isovorticity plots, showing the development of a boundary layer of rapidly varying vorticity as Re increases; third column: scatter plots $\psi\,\, vs\,\, \omega$, showing the emergence of a core region in which $\omega =f(\psi)$ with $f(\psi)\approx$ cst.
}
\label{HighRe}
\end{figure}

Figure \ref{HighRe} shows the results of finite-element computations using the FreeFem++ library and meshes of typically $10^5$ triangles.
Here a relatively small angle $\alpha=0.1 \approx 5.7^{\tn{o}} $ was chosen [$(\alpha/\pi)^{1/2}\approx 0.1784$];   $\theta$ is still measured from the downward vertical, and the moving sleeve still occupies the sector $-\alpha<\theta<\alpha$.  It is appropriate to introduce an alternative Reynolds number  $\tn{Re}_{1}= \Omega(\alpha/\pi)^{1/2}\, a^2/\nu=\tn{Re}(\alpha/\pi)^{1/2}$\, based on the core angular velocity  (see below).  The following points may be noted:

 \noindent (i)  The first row shows results for Re $=0$; these are entirely compatible with the analytical results described above, and provide confidence in the accuracy of the numerical procedure. The scatter plot $\omega$ versus $\psi$ for Re $= 0$ [figure \ref{HighRe}(c)] shows that on nearly all streamlines $\psi=$ constant,  $\omega$ is far from constant, its actual distribution being entirely controlled by viscous diffusion.

\noindent (ii) At Reynolds number Re $ = 10^{2}$ ($\tn{Re}_{1}\approx 18$, second row), the break in symmetry noted above is evident, this being more marked for the vorticity contours [figure \ref{HighRe}(e)] that are swept  in the direction of the flow (an effect limited by viscous diffusion).  At this relatively low Reynolds number,  figure \ref{HighRe}(f) shows no evidence of a functional relationship of the form $\omega=f(\psi)$.

\noindent (iii) At Reynolds number Re $ = 10^{3}$ ($\tn{Re}_{1}\approx 178$, third row), a boundary layer grows from the location of forcing induced by the moving sleeve; this boundary layer `overlaps itself' after one complete revolution, forming the beginning of a spiral structure 
[figure \ref{HighRe}(h)] that extends towards the centre of the cylinder. The streamlines are nearly circular, but displaced slightly from the centre of the cylinder.  Figure \ref{HighRe}(i)  still shows no evidence of a functional relationship  between $\omega$ and $\psi$.

\noindent (iv) At Reynolds number Re $ = 10^{4}$ ($\tn{Re}_{1}\approx 1780$, fourth row), the spiral structure of the boundary layer becomes more concentrated near the boundary, and a functional relationship $\omega=f(\psi)$ does emerge extending over a radial extent ($r/a\lesssim 0.75$) [figure \ref{HighRe}(\emph{l})]. The function $f(\psi)$ is close to the constant value $2\Omega(\alpha/\pi)^{1/2} = 0.357$ (with $\Omega=1$).   As noted by Batchelor (1956), the time required to establish a steady state increases with increasing Reynolds number;  here, likewise, a long computational time is required before the steady state is attained.
\vskip 2mm
\noindent\emph {Relaxation to steady state}
\vskip 2mm
\noindent  If we start from a state of rest and the sleeve forcing is `switched on' at time $t=0$, the time required to reach a steady state may be expected to increase with Reynolds number.  As argued by Batchelor (1956), the ultimate steady should consist of  a core flow of uniform vorticity with angular velocity $\Omega_{1}=\Omega(\alpha/\pi)^{1/2}$  inside a boundary layer on $r=a$ of thickness O(Re$^{-1/2}$).  With  $\tn{Re}\!\gg \!1$, the boundary layer with its spiral structure may be expected to reach a steady state in a time of order $\tn{{Re}}^{1/3}$$\Omega^{-1}$, in the manner identified by Rhines \& Young (1982). At this stage the core streamlines are effectively circular with $\psi_{\tn{core}}=\psi_{c}(r,t)$ say, and so $\omega_{\tn{core}}=-\nabla^{2}\psi_{c}=\omega_{c}(r,t) =f(\psi_{c}, t)$, for some function $f(\psi_{c}, t)$. The asymptotic behaviour of this function may be determined as follows.
\begin{figure}
\begin{center}  
\includegraphics*[width=0.28\textwidth,  trim=0mm 0mm 0mm 0mm]{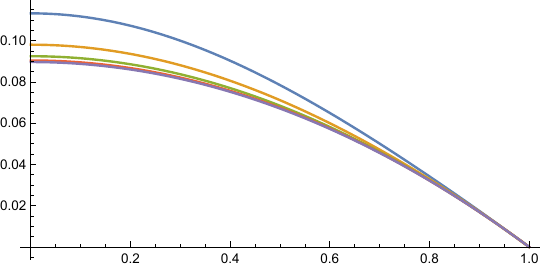} \qquad
\includegraphics*[width=0.28\textwidth,  trim=0mm 0mm 0mm 0mm]{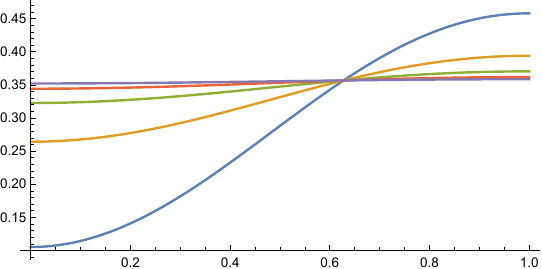}\qquad
 \includegraphics*[width=0.28\textwidth,  trim=0mm 0mm 0mm 0mm]{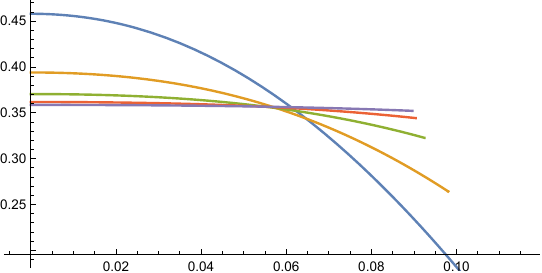} \\ 
\vskip 1mm
\qquad(a) \qquad \qquad\qquad\qquad  \qquad \qquad(b) \qquad \qquad\qquad \qquad\qquad\qquad(c)
\end{center}
\caption{(a) The function $\psi_{c}(r,\tau)$ for $\tau=\lambda\nu\, t=1,2,3,4,5$, exhibiting relaxation to the ultimate steady state $\psi_{c}(r)$; (b) the corresponding vorticity $\omega_{c}(r,\tau)$, tending to the constant value $2\Omega_{1}$ as $\tau\rightarrow \infty$; (c) the corresponding  function $\omega_{c}=f(\psi_{c},\tau)$.  [$\alpha= 0.1, \,C=\Omega_{1}$]}
\label{Fig_Relaxation}
\end{figure}

First note that in the ultimate steady state $u_{\theta c}(r)=\Omega_{1}r$, $\psi_{c}(r)= \thalf \Omega_{1}(a^2 -r^2)$ and $\omega_{c}(r)= 2\Omega_{1}$. Any radially symmetric perturbation $u_{\theta 1}(r, t)$ from this state satisfies 
$\partial u_{\theta 1}/\partial t=\nu(\nabla^{2}-r^{-2})u_{\theta 1}$. The behaviour will ultimately be dominated by the mode for which $u_{\theta 1}(0,t)$ is finite and $u_{\theta 1}(a,t)=0$;  this mode is $u_{\theta 1}(r,t)=C J_{1}(\lambda r/a) \exp[-\lambda \nu t/a^{2}]$, where $C$ is a constant determined by the initial condition, and $\lambda \approx 3.832$ is the smallest positive zero of the Bessel function $J_{1}(\lambda)$.  The corresponding total streamfunction and  vorticity are then
\be
\psi_{c}(r,t) = \thalf \Omega_{1}(a^2 -r^2)+(C/\lambda) [J_{0}(\lambda r/a)-J_{0}(\lambda)]\,\tn{e}^{-\tau},\,\,\,
\omega_{c}(r,t)=2\Omega_{1}+C\lambda J_{0}(\lambda r/a)\,\tn{e}^{-\tau}\,,
\ee
where $\tau=\lambda \nu t/a^{2}$. Thus the  approach to the ultimate steady state occurs on a dimensional time-scale $\sim a^2/\lambda\nu=\tn{O}[\Omega^{-1}$Re] (much as found by Rhines \& Young 1985).

Without loss of generality,  we may choose the origin of time $\tau$ such that $C=\Omega_{1}$.  With $\alpha=0.1$ (to admit comparison with figure \ref{HighRe}), $\Omega_{1}=(\alpha/\pi)^{1/2}\approx 0.1784$, and the core vorticity asymptotes to $2\Omega_{1}= 0.357$.  With this scaling, the functions $\psi_{c}(r, \tau)$ and  $\omega_{c}(r, \tau)$ are shown in figure \ref{Fig_Relaxation}(a, b) for $\tau=1,2,3,4$ and $5$, and the associated functions $\omega_{c}=f(\psi_{c},\tau)$ are shown in figure  \ref{Fig_Relaxation}(c)  
\vskip 2mm
\noindent\emph {The case $\alpha=\pi/4$}
\vskip 2mm
\begin{figure}
\vskip 3mm
\centerline{
\raisebox{2mm}{(a)} \includegraphics*[width=0.29\textwidth,  trim=80mm 15mm 50mm 11mm]{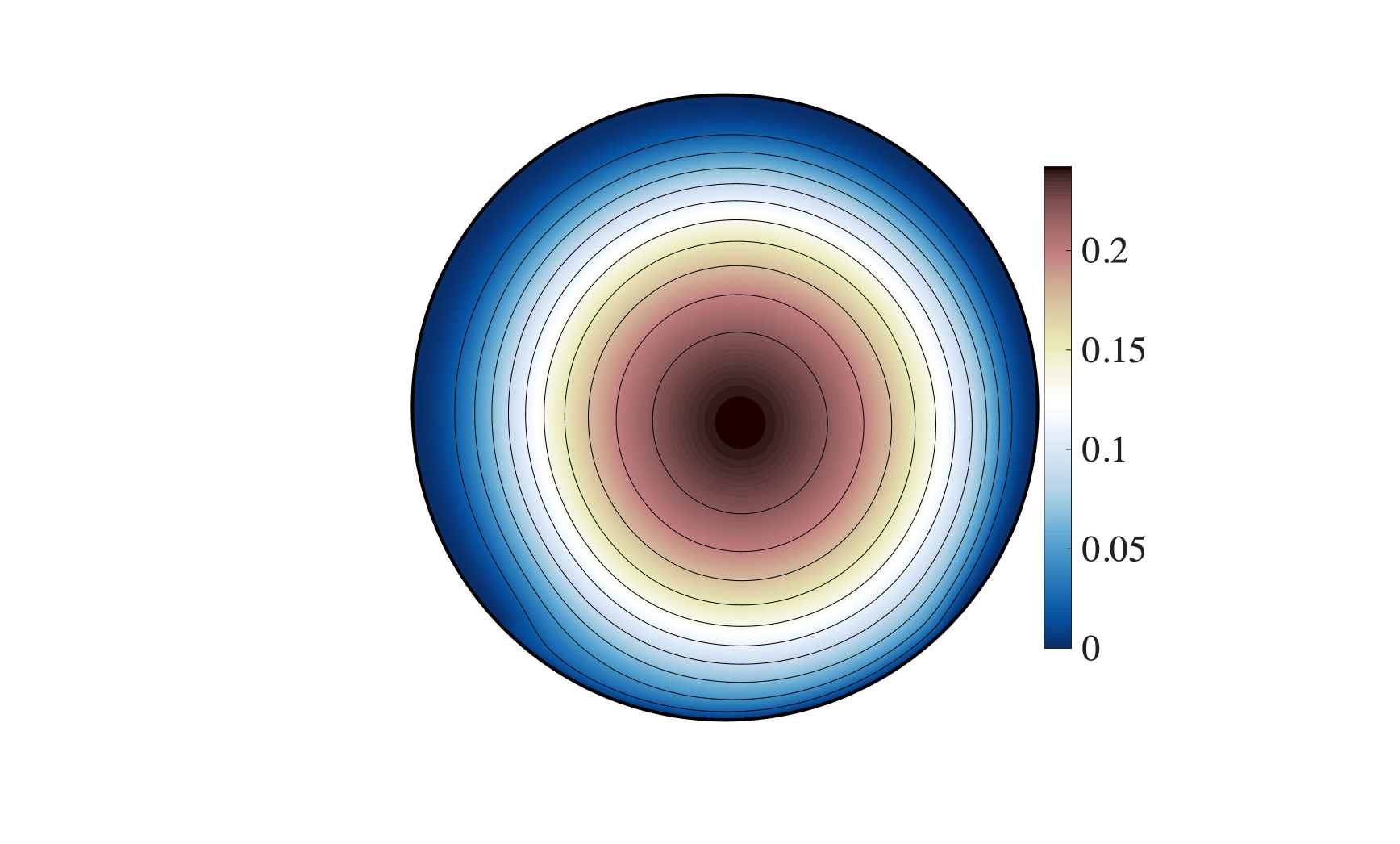}
\raisebox{2mm}{(b)} \includegraphics*[width=0.29\textwidth,  trim=80mm 15mm 50mm 11mm]{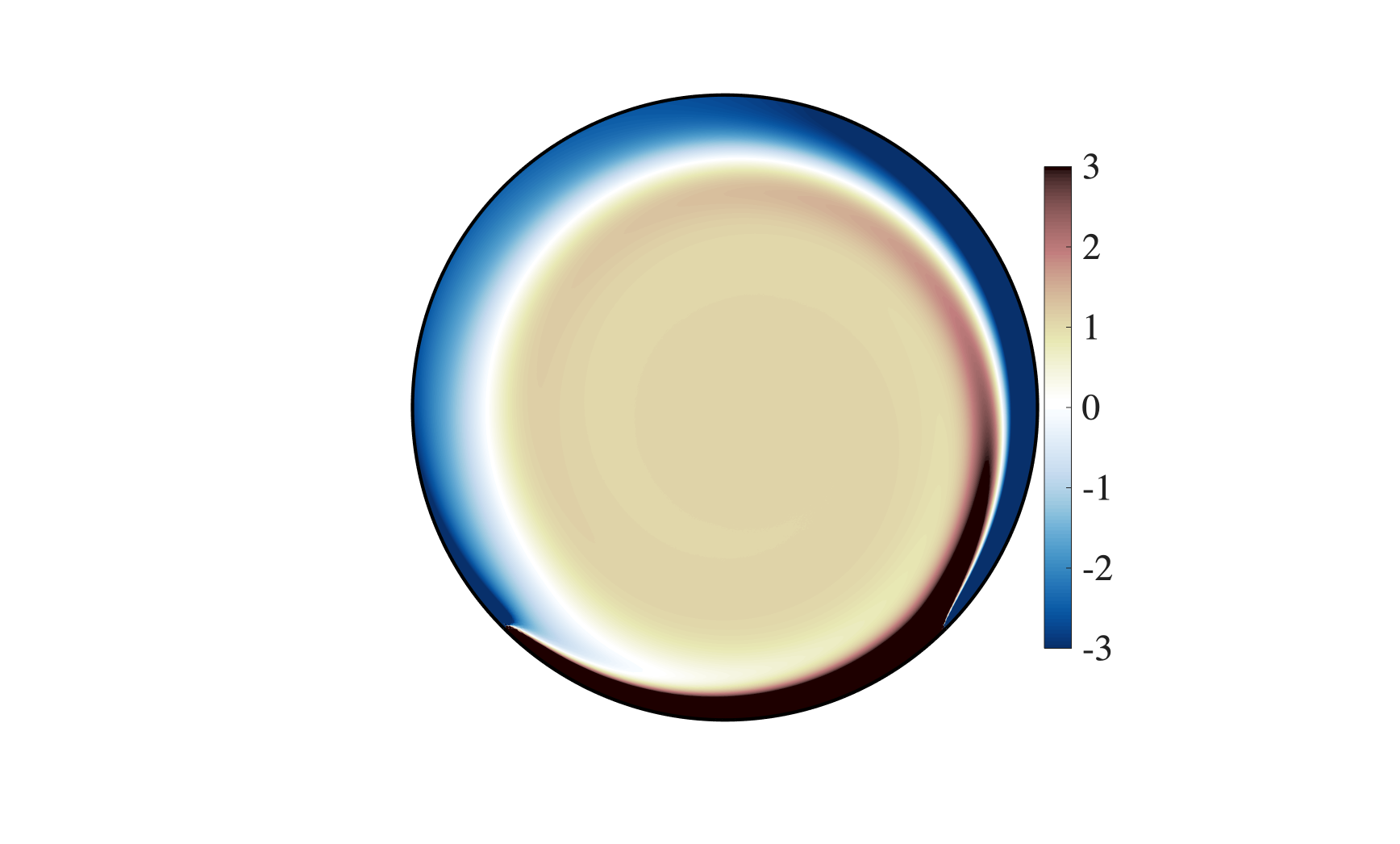}  
\raisebox{2mm}{(c)} \includegraphics*[width=0.30\textwidth,  trim=0mm 0mm 0mm 0mm]{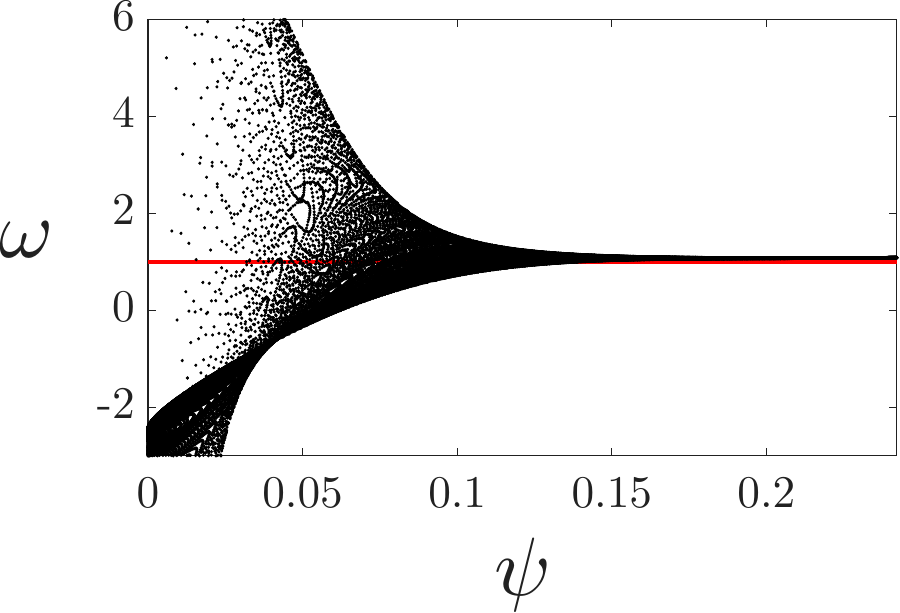}
}
\centerline{
\raisebox{2mm}{(d)} \includegraphics*[width=0.29\textwidth,  trim=80mm 15mm 50mm 11mm]{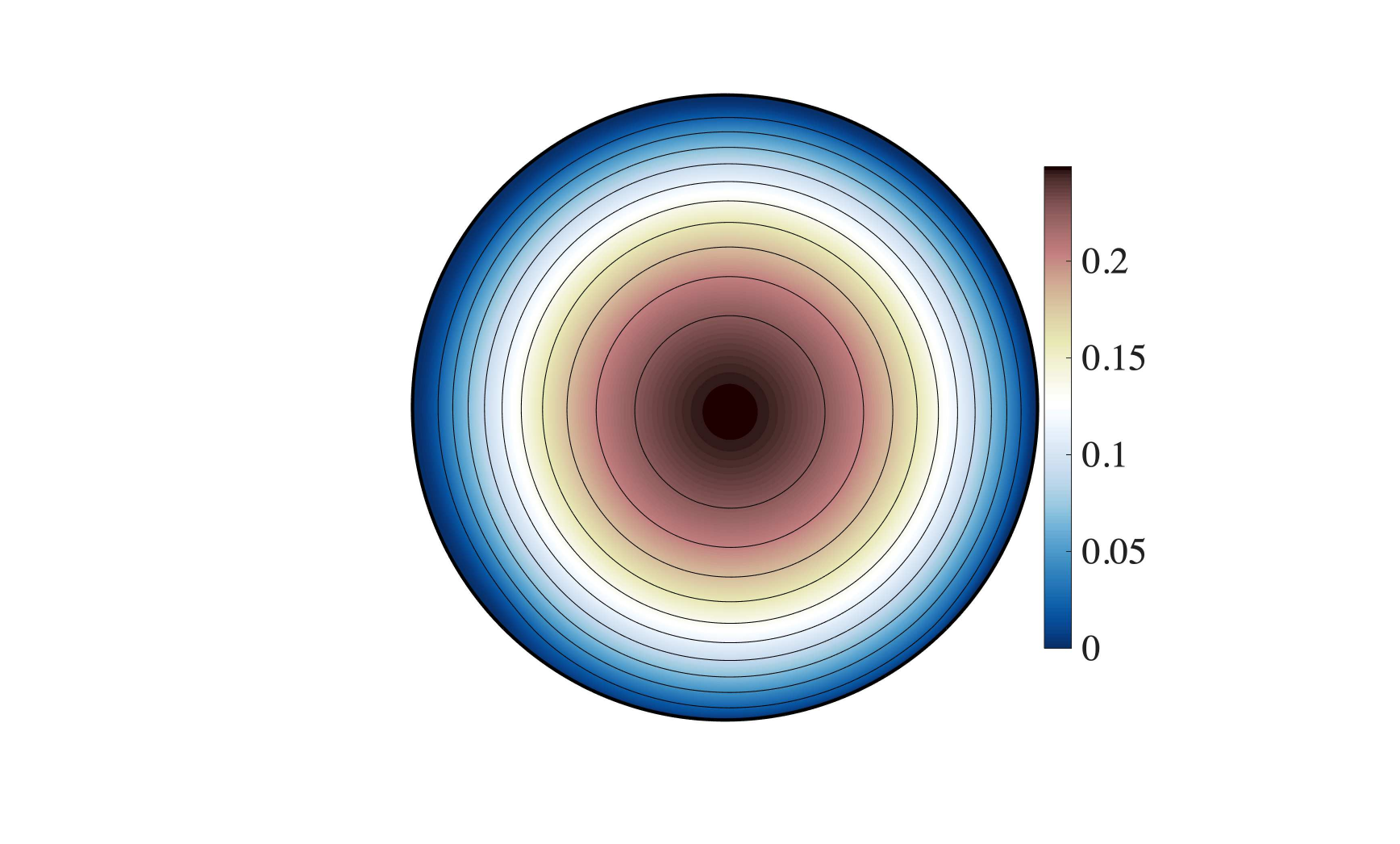}
\raisebox{2mm}{(e)} \includegraphics*[width=0.29\textwidth,  trim=80mm 15mm 50mm 11mm]{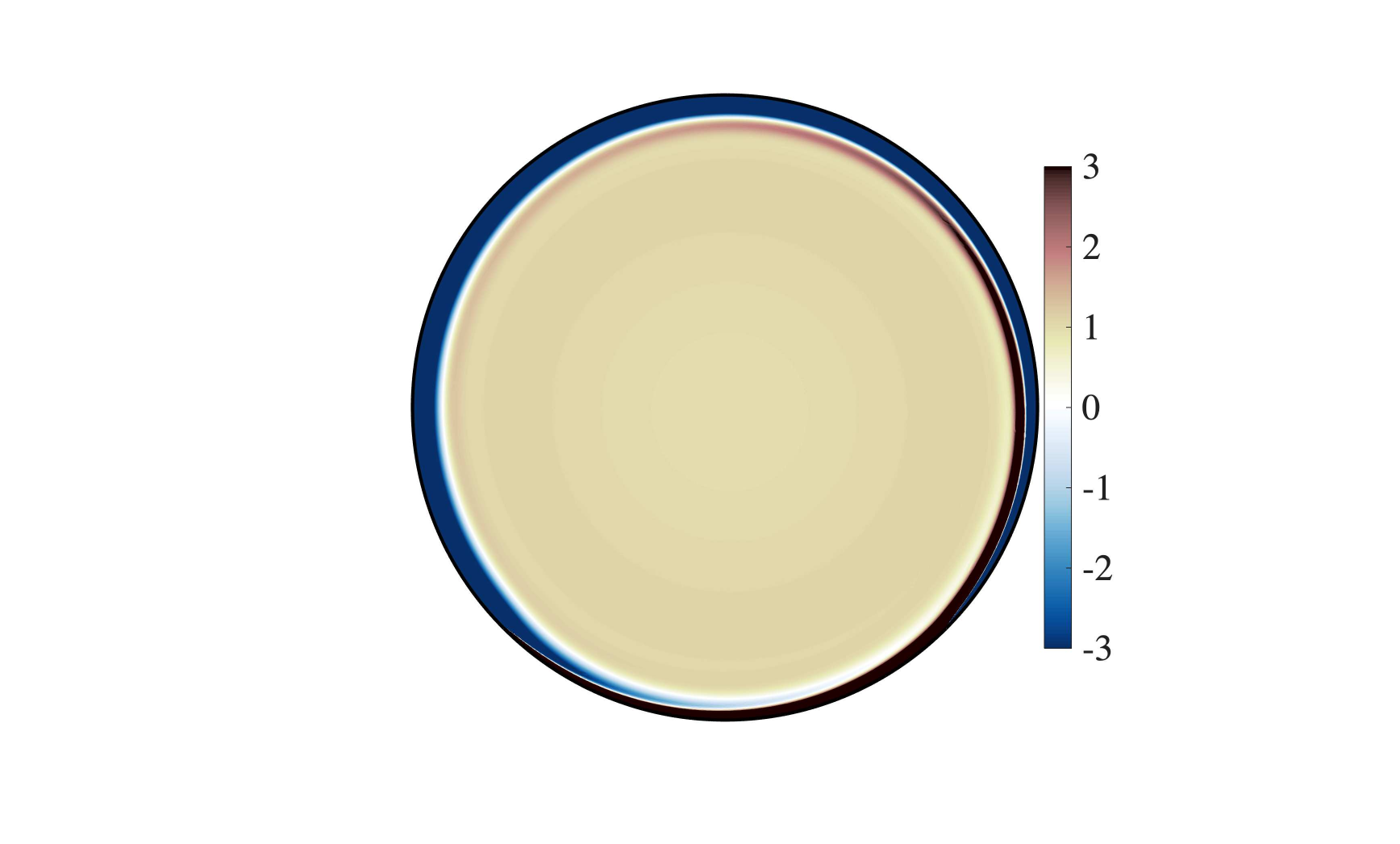}  
\raisebox{2mm}{(f)} \includegraphics*[width=0.30\textwidth,  trim=0mm 0mm 0mm 0mm]{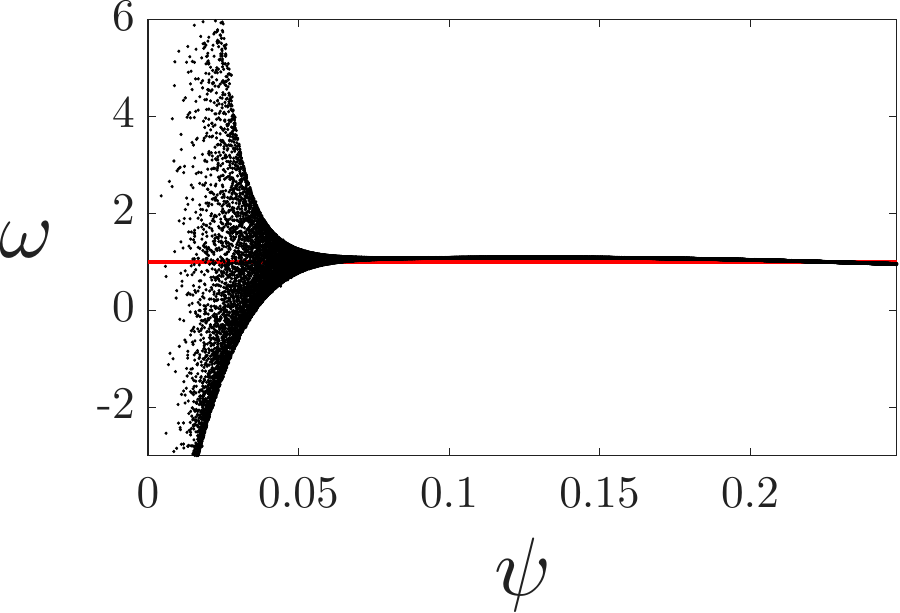}
}
\caption{Numerical results for $\alpha=\pi/4$ and Reynolds number $10^{3}$ (a-c)
  and $10^{4}$ (d-f). Streamline plots on the left (a,d), voritity plot
  (b,e), and scatter plots (c,f).} 
\label{HighRe2}
\end{figure}
Figure \ref{HighRe2} shows streamlines, vorticity and scatter plots for $\alpha=\pi/4$ and $\tn{Re}=10^{3}$ and $10^{4}$.
In figure \ref{HighRe2}(b), the spirals emanating from the points at $\theta=\pm \pi/4$ are evident.  For this case, $\Omega_{1}=1/2$ so that the core vorticity should asymptote to the level 1 (marked by the red lines in the scatter plots).

\section{The limiting half-space situation ($a\rightarrow\infty$)}\label {Sec_half-space}
The behaviour shown in figure \ref {Fig_Streamlines2}(b) suggests that the limiting situation $a\rightarrow\infty$ with $b=\alpha\, a$ and $U_{0}=\Omega\,a$ kept constant
will also be of interest. In this limit, it is expedient to shift the origin to the point $\theta=0,\,r=a$, with now $x=r \sin \theta, y=a-r\cos\theta$;  the fluid then fills the half-space $y>0$, and the  sleeve occupies the position $|x|<b$, moving with velocity $U_{0}$ on the otherwise no-slip boundary $y=0$.   This can be considered as a localised `squirming' action, that could  be produced, for example, by the action of cilia on the surface of an idealised micro-organism providing an effective tangential surface velocity distribution (\citealt{L52}; \citealt{LP09}). 

Consider first the limiting form of the streamfunction (\ref{streamlines1}). For any fixed $(x,y)$ as $a\rightarrow\infty$ with  $b=\alpha \,a$ also fixed, $r^{2}-a^{2}\sim -2ay$, and
\be \label{half-space streamfn1}
\frac{r \sin{(\theta\pm\alpha)}}{a-r \cos{(\theta\pm\alpha)}} = \frac{x\cos{(b/a)}\mp (y-a)\sin{(b/a)}}{a+(y-a)\cos{(b/a)}\pm x\sin{(b/a)}}\sim \frac{x\pm b}{y}\,.
\ee
Hence,  the limiting form of $\psi$ is
\be\label{half-space streamfn}
\psi \sim (U_{0} y/\pi)\left[\tan^{-1}\!\left[(x\!+\!b)/y\right]\!-\!\tan^{-1}\!\left[(x\!-\!b)/y\right]\right]\,.
\ee
Near the singularity at $(b,0)$, with locally $x-b= r\cos{\theta}, y=r\sin{\theta}$, this takes the asymptotic form
\be\label{Taylor_flow}
\psi \sim \thalf U_{0} r(1 -2\,\theta/\pi) \sin{\theta}\,,
\ee
a limiting form of Taylor's (1962) `paint-scraper' solution of the
biharmonic equation.
\begin{figure}
\centerline{
(a)\,\includegraphics*[width=.29\textwidth,  trim=0mm 0mm 0mm 0mm]{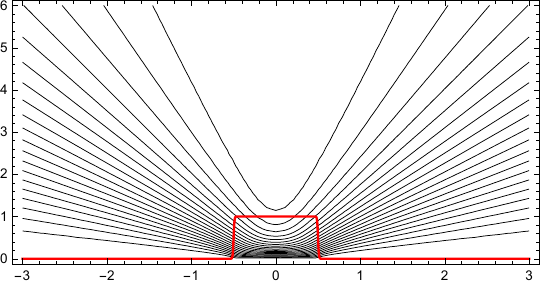}\quad
(b)\,\includegraphics*[width=.29\textwidth,  trim=0mm 0mm 0mm 0mm]{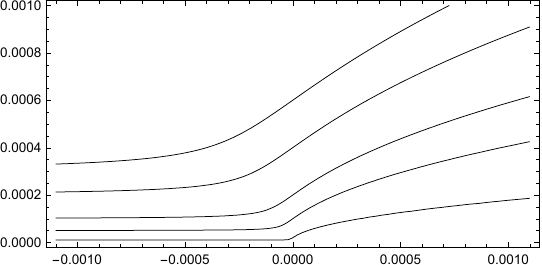}\quad
(c)\,\includegraphics*[width=.29\textwidth,  trim=0mm 0mm 0mm 0mm]{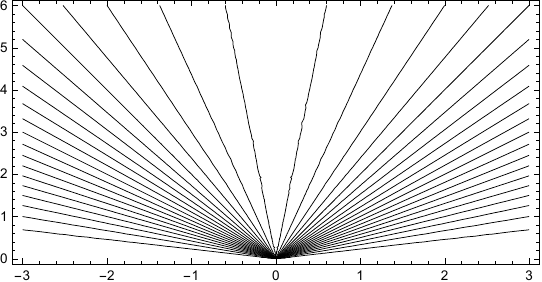}
}
\caption{(a) Streamlines $\psi=$ cst.~with $\psi$ given by
  eqn.~(\ref{half-space streamfn}) with $b=1/2
  U_{0}=1$; the top-hat tangential boundary velocity is indicated in red;  (b) structure of the flow near the singularity at $(b,0)$ (eqn.(\ref{Taylor_flow})); 
(c) limiting form of streamfunction as $b\rightarrow 0$ (eqn.~(\ref{b_to_zero})).}
 \label{Sleeve_streamfn}
\end{figure}
Streamlines for the flow  (\ref{half-space streamfn})  are shown in figure \ref {Sleeve_streamfn}(a), and the local flow structure near the singularity at $(b,0)$ as described by (\ref{Taylor_flow})  is shown in figure \ref {Sleeve_streamfn}(b).

Here again, we may pass to the limit $b\rightarrow 0$, now keeping $Q=U_{0}\,b$ constant. The limiting form of the streamfunction 
(\ref{half-space streamfn}) is
\be\label{b_to_zero}
\psi \sim Q \,y^2(x^{2}+y^{2})^{-1} = Q \sin^2{\theta'}\,,
\ee
where $x=r'\cos{\theta'},\, y=r'\sin{\theta'}$ and $Q= \lim_{b\rightarrow 0}2U_0 b/\pi$;  thus $\tn{Re}=Q/\nu$ becomes the relevant Reynolds number, here assumed small. The streamlines [figure \ref {Sleeve_streamfn}(c)] are obviously purely radial [as already anticipated in figure \ref{Fig_Streamlines2}(c)].

The streamfunction (\ref{b_to_zero}) may be recognised as the low-Re limit of the Jeffery-Hamel flow (\citealt{J15}) between two rigid no-slip planes $\theta'=0$ and  $\theta'=\pi/2$ when a source $Q$ is placed at the point of intersection $r'=0$. In our present situation with fluid domain $0<\theta'<\pi$, there is a flux $-Q$ (converging flow) in the sector $\pi/2<\theta'<\pi$ and a compensating flux $+Q$ (diverging flow) in the sector $0<\theta'<\pi/2$. It is tempting here to try to extend this type of solution to Reynolds numbers $\tn{Re}=Q/\nu >0$,  i.e.~to search  for an exact solution of the Navier-Stokes equations of the form $\psi =Q f(\theta')$ just as for Jeffery-Hamel flow, but with the boundary conditions $f=f'=0$ on both $\theta'=0$ and $\theta'=\pi$ appropriate to the present situation.  However, as shown in Appendix A,  no such solution with purely radial streamlines exists if $0<\tn{Re}\ll 1$.

 \section {Half-space solution of the Stokes equation for arbitrary $U(x)$}\label{half_arbitrary_U}
\vskip 2mm
\noindent Suppose now that a tangential  `squirming' velocity $[U(x),\,0]$ is imposed on the no-slip boundary $y=0$, where $U(x)$ is symmetric $[U(-x)=U(x)]$ and localised in a neighbourhood $(-b, b)$ of $x=0$, but otherwise arbitrary.  We assume that $\tn{Re} =  U_{0}b/\nu\ll 1$, and that inertia forces are negligible  throughout the fluid.  Viewed from a great distance $r=(x^2 +y^2)^{1/2}\gg b$, the fluid boundary $y=0$ exerts in the neigbourhood of $x=0$ a concentrated positive force on the fluid  which might be expected to generate a stokeslet velocity O$(\log{r})$ in the far field. However, as shown below, this stokeslet is compensated by a negative stokeslet distribution on the boundary outside the forcing neighbourhood, such that the velocity does in fact tend to zero (like $r^{-1}$) as $r\rightarrow \infty$. 

 Since, for Stokes flow, $\psi$ satisfies the biharmonic equation, the Fourier transform
\be
\hat{\psi}(k,y)= \int_{0}^{\infty}\psi(x,y)\cos{kx}\,\,\textnormal{d}x, \quad\textnormal{with inverse}\,\, \psi(x,y)=\frac{2}{\pi}\int_{0}^{\infty}\hat{\psi}(k,y)\cos{kx}\,\,\textnormal{d}k,
\ee
 satisfies $(\partial ^2/\partial y^2 -k^2)^{2}\hat{\psi}(k,y)=0$, and the  solution that decays to zero as $y\rightarrow\infty$ and satisfies $\hat{\psi}(k,0)=0$ \,is\, $\hat{\psi}(k,y)=A(k)y e^{-ky}$, where  $A(k)$ is determined by the condition  $\partial\psi/\partial y=U(x)$ on $y=0$. The velocity component $\hat{u}(k,y)\equiv \partial\hat{\psi}(k,y)/\partial y=A(k)(1-ky) e^{-ky}$, so that with  $\hat{U}(k)= \int_{0}^{\infty}U(x)\cos{kx}\,\textnormal{d}x$,  the result $A(k)= \hat{U}(k)$ follows immediately. Thus, if $ \hat{U}(k)$ is known,  $\hat{\psi}(k,y)$, and so $\psi(x,y)$, are fully determined.

 \subsection{Proof that the tangential stress on the boundary integrates to zero}
\vskip 2mm
\noindent The viscous tangential stress on the boundary $y=0$ is
\be\label{bdy_stress}
\tau(x) =  \mu\, \left.\frac{\partial u}{\partial y}\right|_{y=0} = -\frac{4\mu}{\pi}\int_{0}^{\infty}k \hat{U}(k)\cos{kx} \,\textnormal{d}k
 = -\frac{4\mu}{\pi}\int_{k=0}^{\infty}\frac{\sin{kx}}{x} \,\textnormal{d}\left[k \hat{U}(k)\right]\,,
\ee
on integration by parts, and provided $k  \hat{U}(k)\rightarrow 0$ as $k\rightarrow\infty$.
The net tangential force on the boundary is $F=2\int_{0}^{\infty}\tau(x)\,\textnormal{d}x$. Here, we may change the order of integration, and, noting that $\int_{0}^{\infty} x^{-1} \sin{kx}\,\textnormal{d}x=\pi/2$, we obtain
\be\label{force_zero}
F= -4\mu \int_{k=0}^{\infty}\textnormal{d}\left[k \hat{U}(k)\right] = -4\mu \left[k\hat{U}(k)\right]_{0}^{\infty} =0,
\ee
again provided $k  \hat{U}(k)\rightarrow 0$ as $k\rightarrow\infty$. Hence, as anticipated above, the integrated stress, equivalent to the integrated stokeslet density on $y=0$, is zero, and it is this property that allows for a well-behaved low-Re solution throughout the fluid domain.

\subsection{Two cases of special interest}
\begin{figure}
\begin{center}
(a)\includegraphics*[width=.45\textwidth,  trim=20mm 20mm 20mm 11mm]{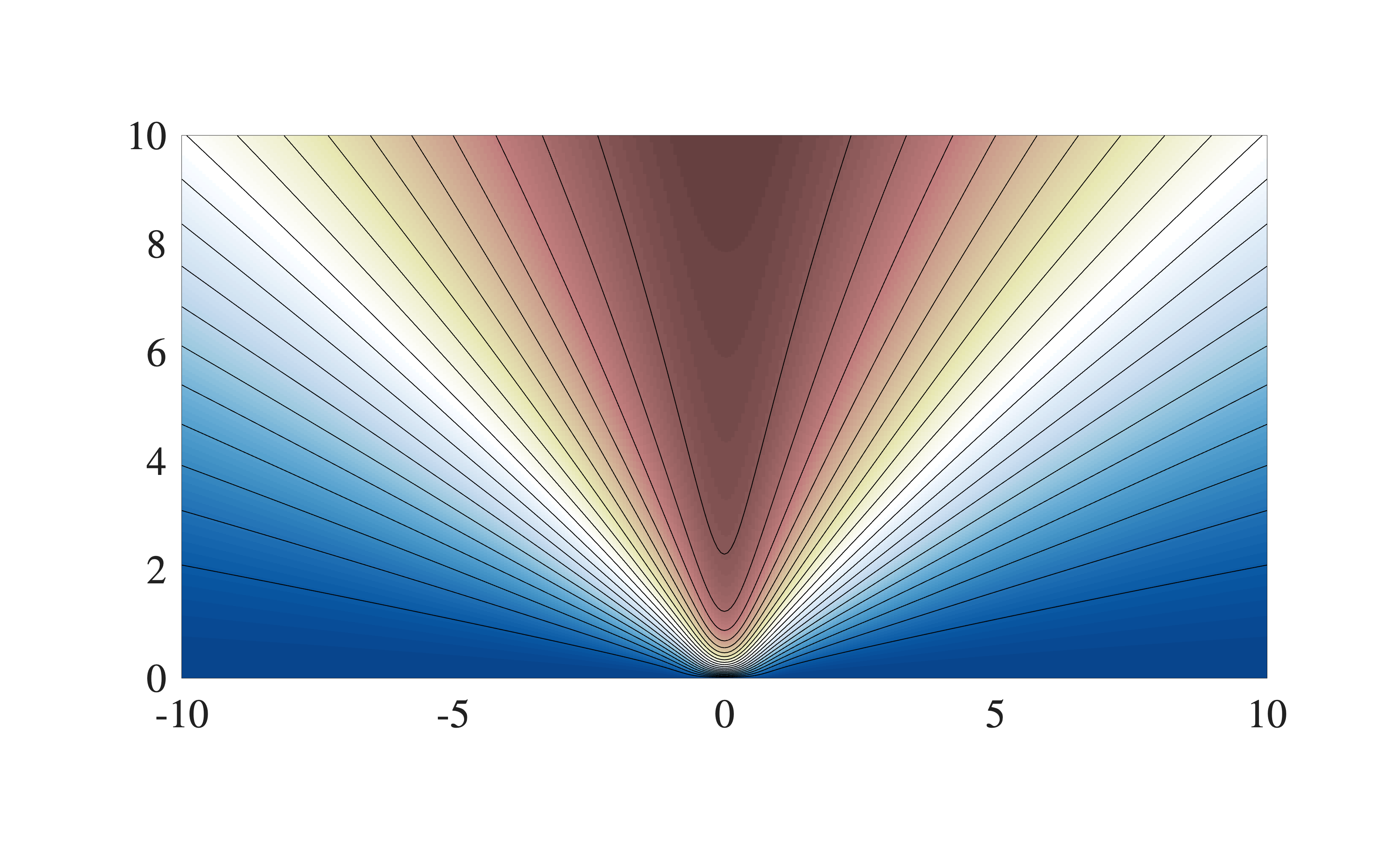}\qquad
(b)\includegraphics*[width=.35\textwidth,  trim=0mm 0mm 0mm 0mm]{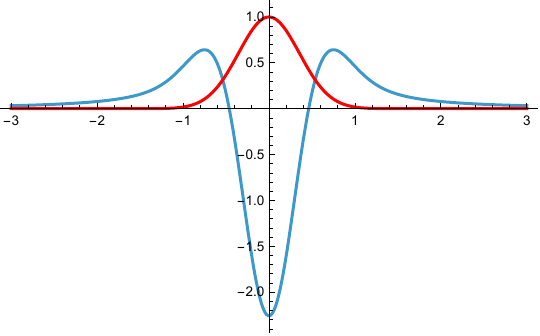}
\end{center}
\caption{(a) Streamlines $\psi=$ cst. for the case
  $U(x)=U_{0}\exp(-x^2/b^2)$ with $b=\thalf, U_{0}=1$; (b) $U(x)$ (in red), and the corresponding  normalised tangential stress distribution on $y=0$, $\tau(x)/2\mu$ (in blue). }
 \label{Fig_half-space}
\end{figure}

\vskip 2mm
 \noindent (a) \emph {The case of a Gaussian profile,} $U(x)=U_{0}\exp{(-x^{2}/b^2)}$ [see figure~\ref{Fig_half-space}(a)].
   \vskip 1mm
 \noindent For this case, $\hat{U}(k)= \thalf \sqrt{\pi} U_{0}b\exp{[-\tfourth b^{2}k^{2}]}$. 
The streamlines $\psi=$ cst.~are as plotted in figure~\ref{Fig_half-space}(a) and the normalised stress distribution $\tau(x)/2\mu$ on the boundary is shown in  figure~\ref{Fig_half-space}(b). The velocity component  $u(x,y)=\partial \psi/\partial y$ is  given by
\be
u(x,y)= \frac{b}{\sqrt{\pi}}\int_{0}^{\infty}(1-ky) \exp\left[-(ky+\tfourth b^{2}k^{2})\right]\cos{kx}\,\textnormal{d}k.
\ee
It may be shown that, for $|x|\ne 0$,  $u(x,y)=$ O$ (r^{-1})$ as $r \rightarrow \infty$ [the same is true of the component $\varv (x,y)$], but that, exceptionally, $u(0,y) \sim y^{-3}/\sqrt{\pi}$ as $y\rightarrow +\infty$.
 \vskip 3mm
 \noindent (b) \emph {The case of the top-hat profile} $U(x)=U_{0}$ for $ |x| \le b$,  and  $U(x)=0$  otherwise  (the analogue of the Batchelor `sleeve' situation). 
  \vskip 1mm
  \noindent For this case, $\hat{U}(k)=(U_{0}/k)\sin{kb}$.  Now there are stress singularities at the points $(\pm b,0)$, where the boundary velocity is discontinuous; this is why $k \,\hat{U}(k)$ does not here tend to zero  as $k\rightarrow\infty$. However, the singularity at $x=b$ can be resolved by replacing the velocity discontinuity by a uniform velocity gradient $(2\delta)^{-1}$  for small $\delta$, between $x=b-\delta$ and $x=b+\delta$ (and symmetrically at $x=-b)$;  the Fourier transform 
then becomes  $\hat{U}(k)= U_{0}\sin{kb}\sin{k\delta }/k^{2}\delta $, which does now satisfy the condition $k  \hat{U}(k)\rightarrow 0$ as $k\rightarrow\infty$ for all $\delta>0$.  The associated integrated force on the plate is therefore zero, no matter how small $\delta$ may be. 
The streamfunction in this case is
\be \label{Sleevestreamfn}
\psi(x,y)=\frac{2U_{0}}{\pi}\int_{0}^{\infty}\frac{\sin{kb}}{k}y\, \tn{e}^{-ky}\cos{kx}\,\tn{d}k
= \frac{U_{0}y}{\pi}\left[\tan^{-1}\!\left(\!\frac{b\!+\!x}{y}\!\right)\!-\!\tan^{-1}\!\left(\!\frac{x\!-\!b}{y}\!\right)\right]\,,
\ee
confirming the correctness of the asymptotic result  (\ref{half-space streamfn}).

\section{Behaviour in a semi-circular domain for increasing Reynolds number}\label{semi-circular}
\vskip 2mm
\noindent Numerical techniques are evidently needed to explore the more complex behaviour that  occurs with increasing $\tn{Re}$. For this purpose we restrict the flow to the semi-circular domain $\{0<\theta<\pi, \,r< R_{0}\}$, where $ R_{0}\gg b$. [A Prandtl-Batchelor flow in a similar geometry, with tangential velocity prescribed on $r= R_{0}$ and zero stress on $y=0$  has been  recently investigated by \citealt{V22}; our situation is very different in that the boundary $ r=R_{0}$ in our case is remote from the region where the moving sleeve drives the flow.]   We use $b=1/2$, $R_{0}= 60$, and we assume zero tangential stress on $r=R_{0}$, in order to minimise the effect of this part of the boundary, and to avoid the appearance of corner eddies when Re = 0; [such eddies are unavoidable if a no-slip condition is imposed on the whole boundary (\citealt{M64})].

\begin{figure}
\leftline{
\raisebox{2mm}{(a)} \includegraphics*[width=0.48 \textwidth,  trim=10mm 28mm 0mm 28mm]{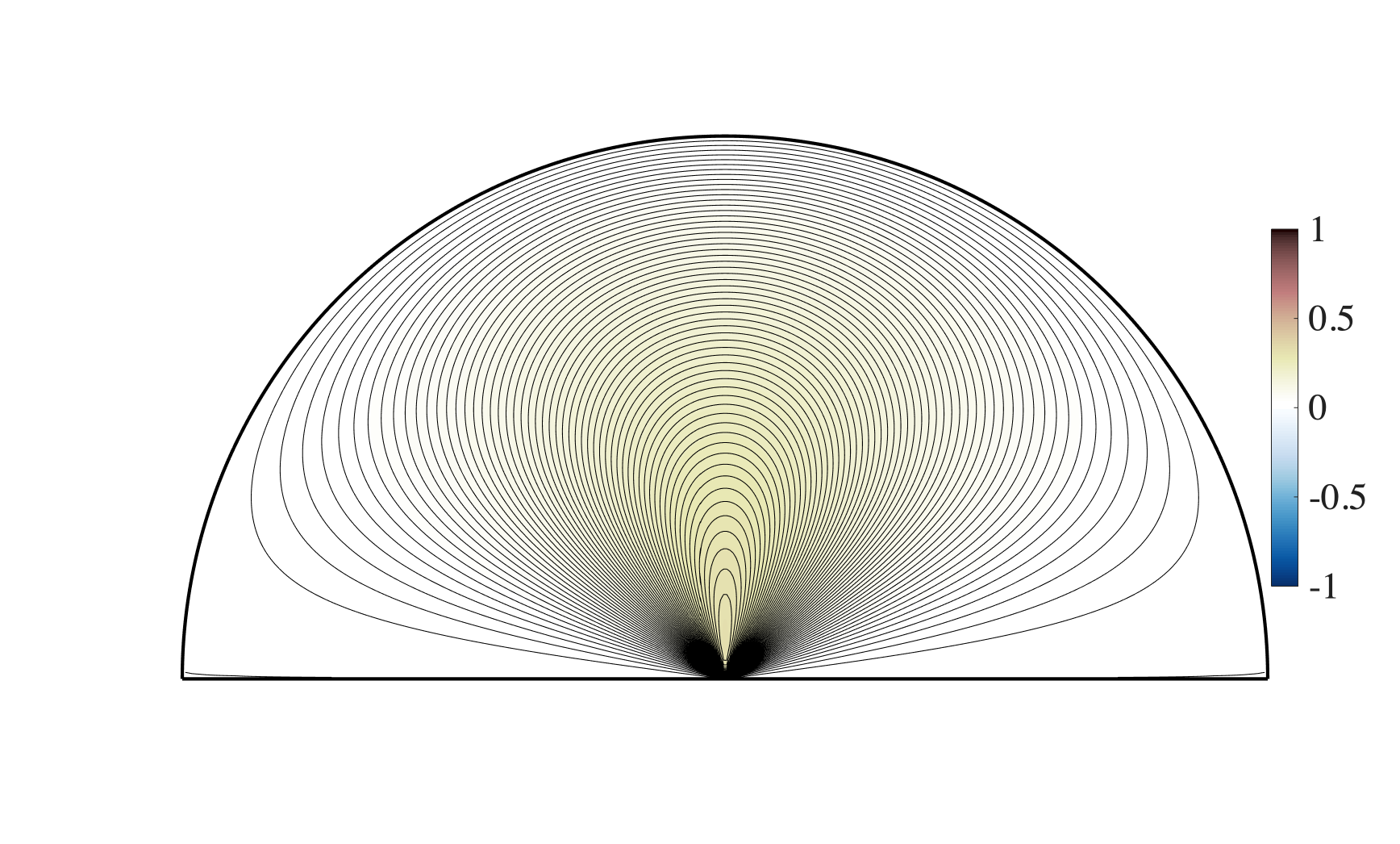}}
\leftline{  
\raisebox{2mm}{(b)}  \includegraphics*[width=0.48 \textwidth,  trim=10mm 28mm 0mm 28mm]{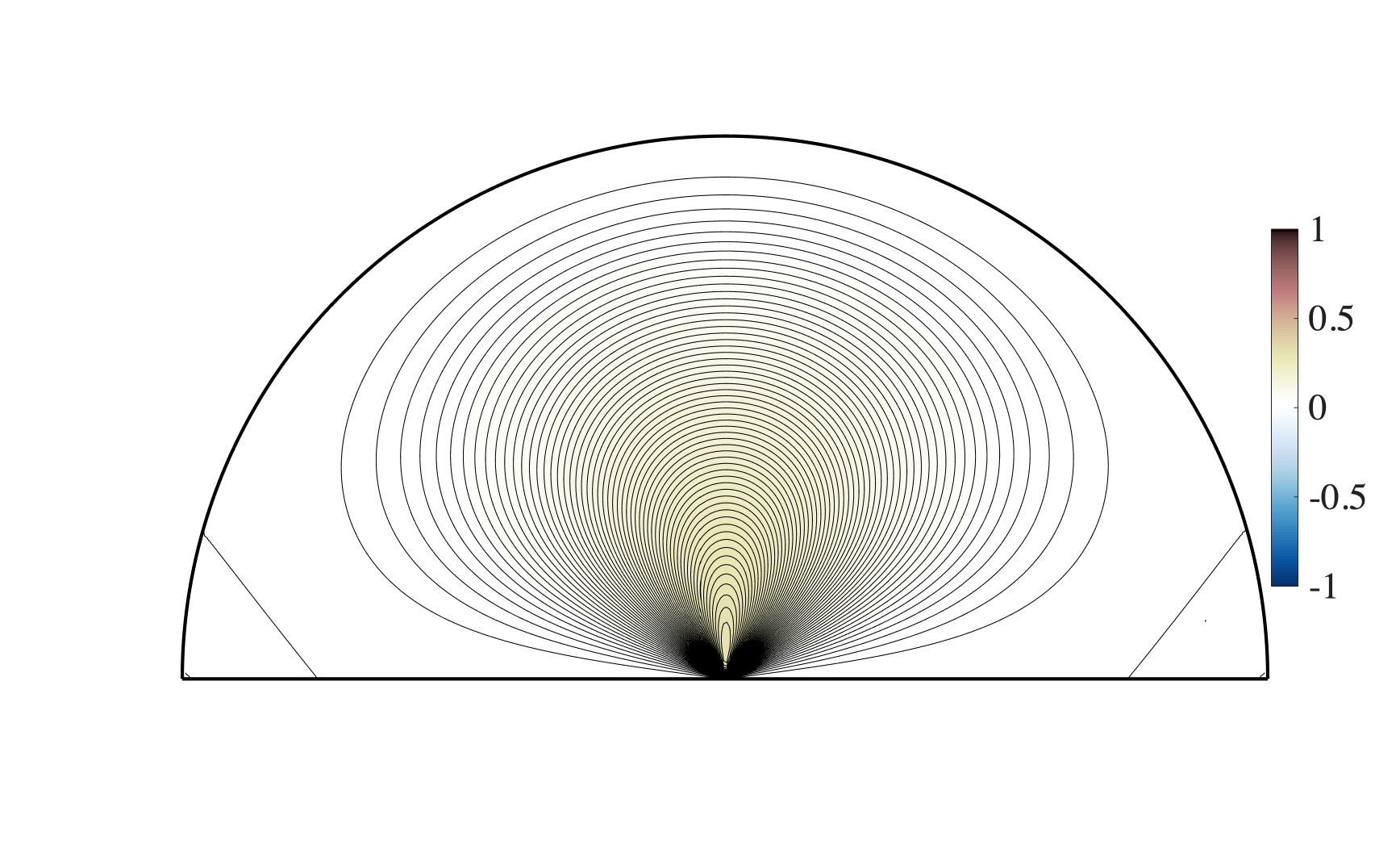}
\raisebox{2mm}{(c)}  \includegraphics*[width=0.48 \textwidth,  trim=10mm 28mm 0mm 28mm]{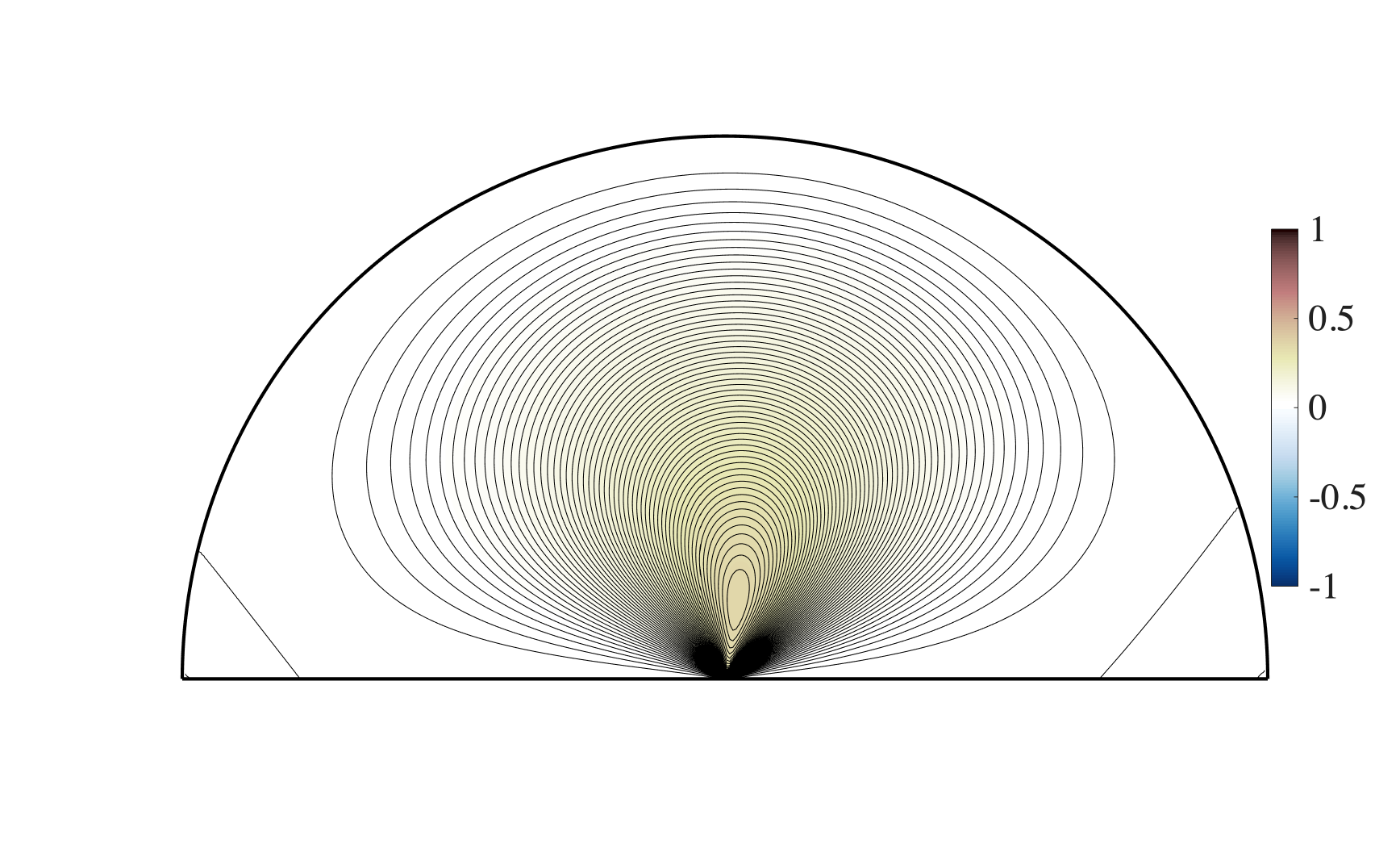}}
\leftline{
\raisebox{2mm}{(d)} \includegraphics*[width=0.48 \textwidth,  trim=10mm 28mm 0mm 28mm]{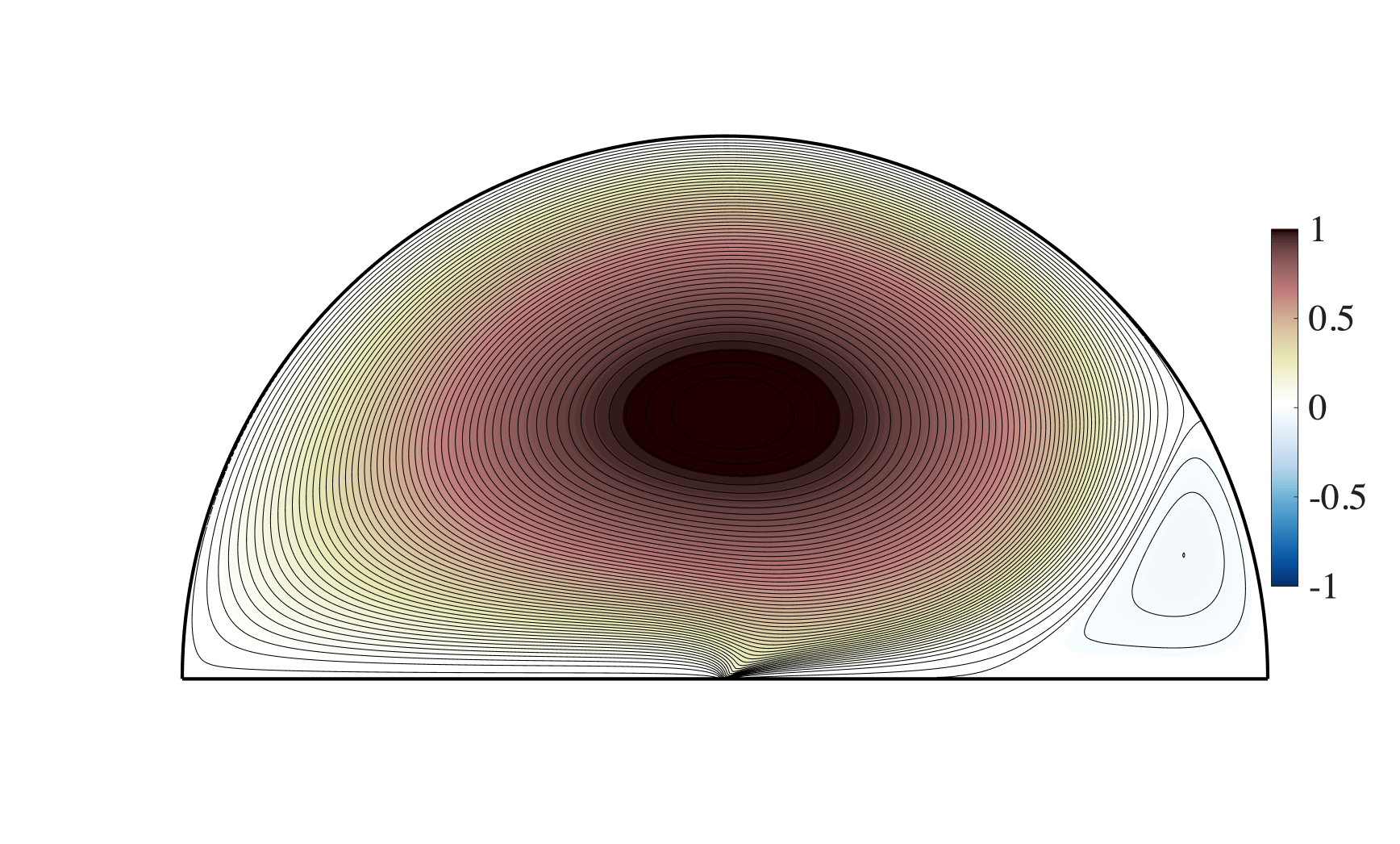}
\raisebox{2mm}{(e)} \includegraphics*[width=0.48 \textwidth,  trim=10mm 28mm 0mm 28mm]{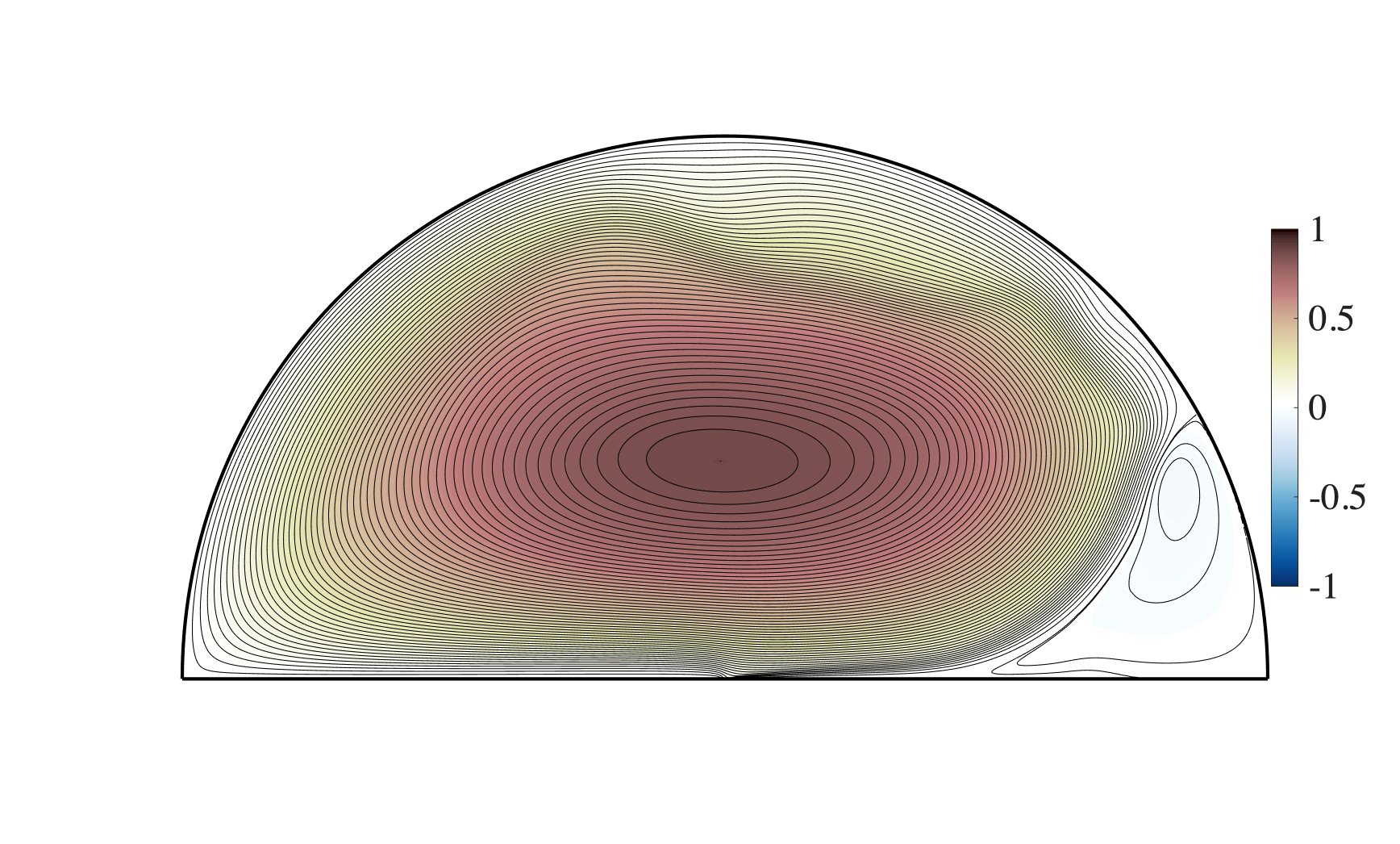}
}
\leftline{
\raisebox{2mm}{(f)} \includegraphics*[width=0.48 \textwidth,  trim=10mm 28mm 0mm 28mm]{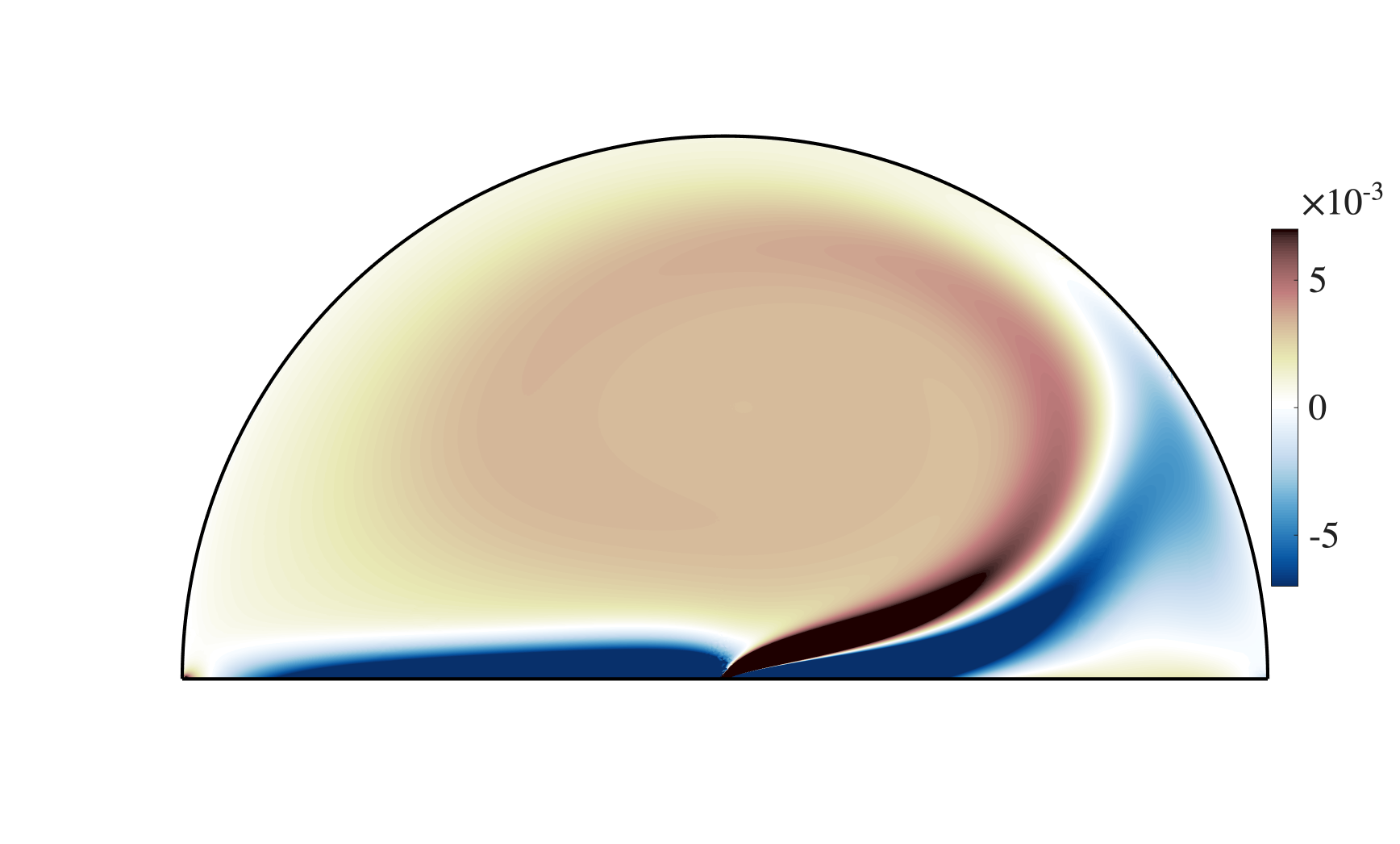}
\raisebox{2mm}{(g)} \includegraphics*[width=0.48 \textwidth,  trim=10mm 28mm 0mm 28mm]{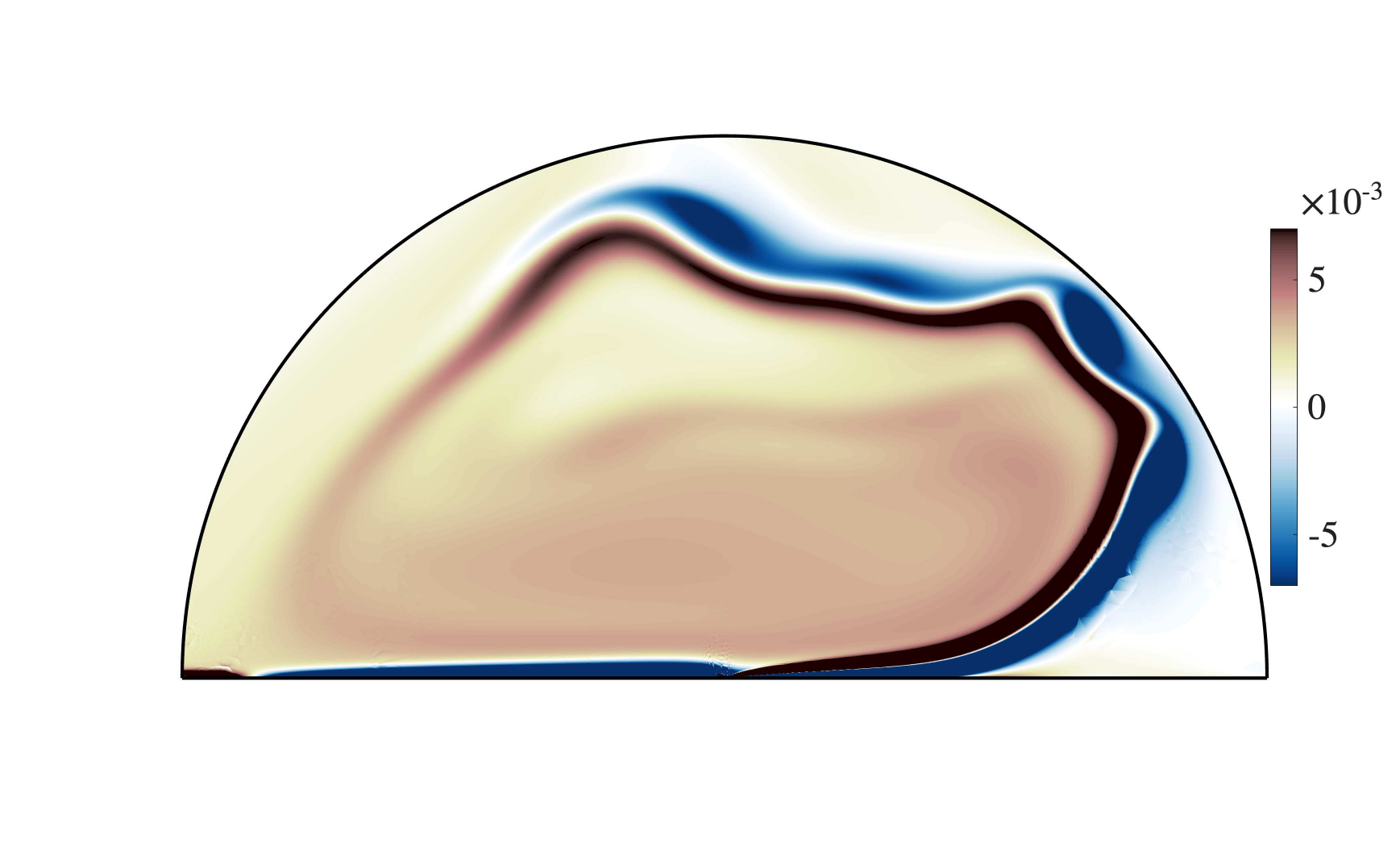}
}
\vskip 1mm
\leftline{
\raisebox{2mm}{(h)} \includegraphics*[width=0.47 \textwidth,  trim=10mm  0mm 0mm 0mm]{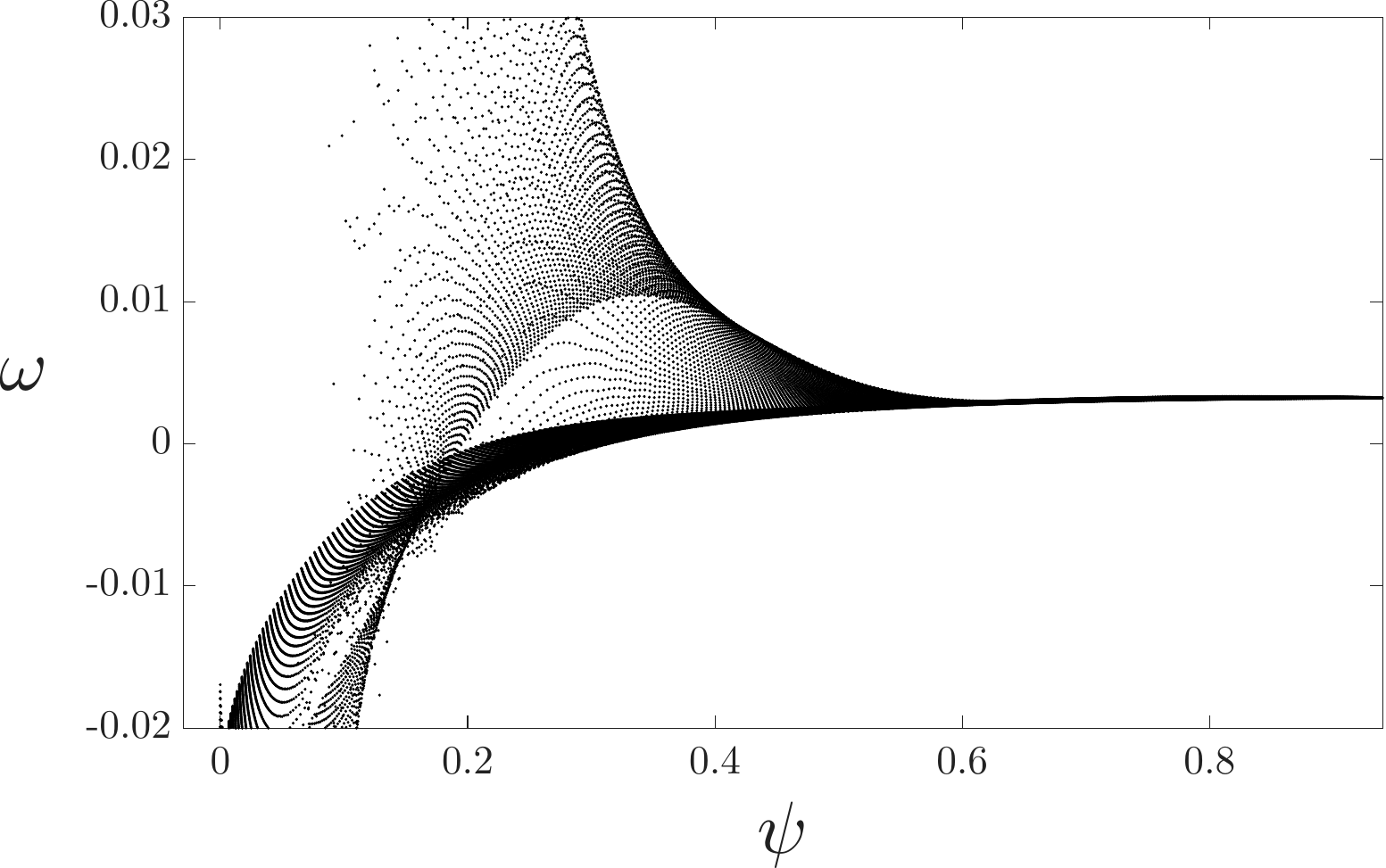}
\hskip 1mm
\raisebox{2mm}{(i)} \includegraphics*[width=0.47 \textwidth,  trim=10mm 0mm 0mm 0mm]{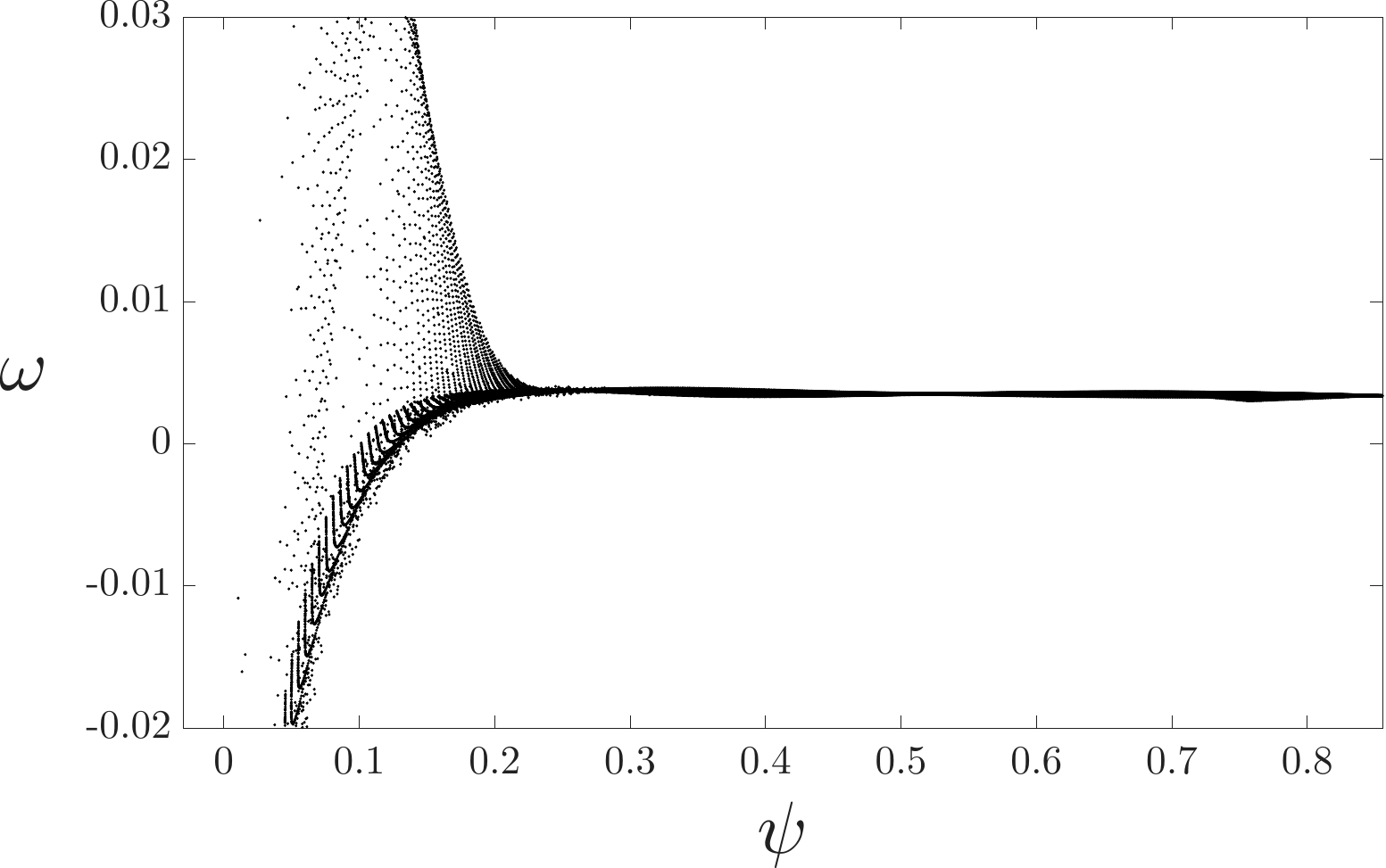}
}
\caption{Streamline patterns and profiles for the half-space problem driven
  by a moving sleeve at $|x|\le 1/2$ with a semi-circular stress-free
  boundary at $r=R_{0}=60$; (a)  $\tn{Re}=0$: the flow is symmetric about
  the axis $x=0$ and there are no corner eddies as the outer boundary is stress-free;
  (b) $\tn{Re}=1$: the flow is still approximately symmetric but corner eddies driven by
  weak inertia appear in both corners; (c) $\tn{Re}=10$: the symmetry is
  clearly broken; (d) $\tn{Re}=100$: {(e) $\tn{Re}=1000$:} a wall jet
  appears downstream of the sleeve, and separation is caused at
$x\approx 32$ by the adverse pressure gradient associated with the presence of the outer
  boundary; the wall-jet structure is influenced by the `external'  
  recirculating flow; (f,g) isovorticity contours for $\tn{Re}=100,1000$; the
  jet is evident; (h,i) scatter plots for these two cases.
{It is not clear whether $\tn{Re}=1000$ remains time dependant or
  whether it will eventually settle to a steady state. }}
  
\label{Fig_wall_jet_streamlines}
\end{figure} 

Figure \ref{Fig_wall_jet_streamlines} shows sample streamline patterns for
$\tn{Re}=  0,\,1,\,10,\ 100$ and $1000$.  The  symmetry evident at Re = 0  is obviously broken when $\tn{Re} > 0$. This is already evident at the relatively low Reynolds number 
$\tn{Re}=10$, where the flow separates forming corner eddies in both corners. Separation is associated with the adverse pressure gradient induced by the presence of the outer boundary at $r=R_{0}$.  When Re increases to 100, the asymmetry becomes much more pronounced, with a wall jet appearing downstream of the moving sleeve  and separating at $x\approx 32$.  [With further increase of $\tn{Re}$,  the separation point moves towards the half-way point $x=30$, and we think it likely that this is the asymptotic location of separation as $\tn{Re} \rightarrow\infty$.] Again the question arises as to what extent the vorticity is uniform in the primary eddy when $\tn{Re}\gg 1$.

For $\tn{Re}\gg 1$, a boundary layer of Blasius type develops from the point $\{x=-b, \,y=0\}$ on the moving sleeve; for $x>b$, this must presumably evolve into a wall jet of the type analysed by \cite{G56}.  This is characterised by the Glauert constant 
\be\label{Glauert_constant}
G=\int_{0}^{\infty}u\left\{\int_{y}^{\infty} u^2 \tn{d}y_{1}\right\} \tn{d}y,
\ee
where $u=\partial\psi/\partial y$ is the $x-$component of velocity in the jet. The wall-jet flow, as determined by Glauert,  is then given in self-similar form by
\be\label{Glauert_solution}
 u(x,y)= \left(5G/2\nu x \right)^{1/2}f'_{G}(\eta)\,,\quad \tn{ where} \,\,\eta=(5G/32\nu ^{3})^{1/4} (y/x^{3/4})\, .
\ee
The parameter $G$ can be estimated from the structure of the Blasius profile at  some position $x=\alpha\,b$ in the interval $-b \lesssim x\lesssim b$: this gives
\be\label{G_estimate}
 G \approx (1+\alpha) b^{2}U^{3}/\tn{Re},
\ee
 [for details, see Appendix B].
\begin{figure}
\centerline{(a)
\includegraphics*[width=0.47 \textwidth,  trim=0mm 0mm 0mm 0mm]{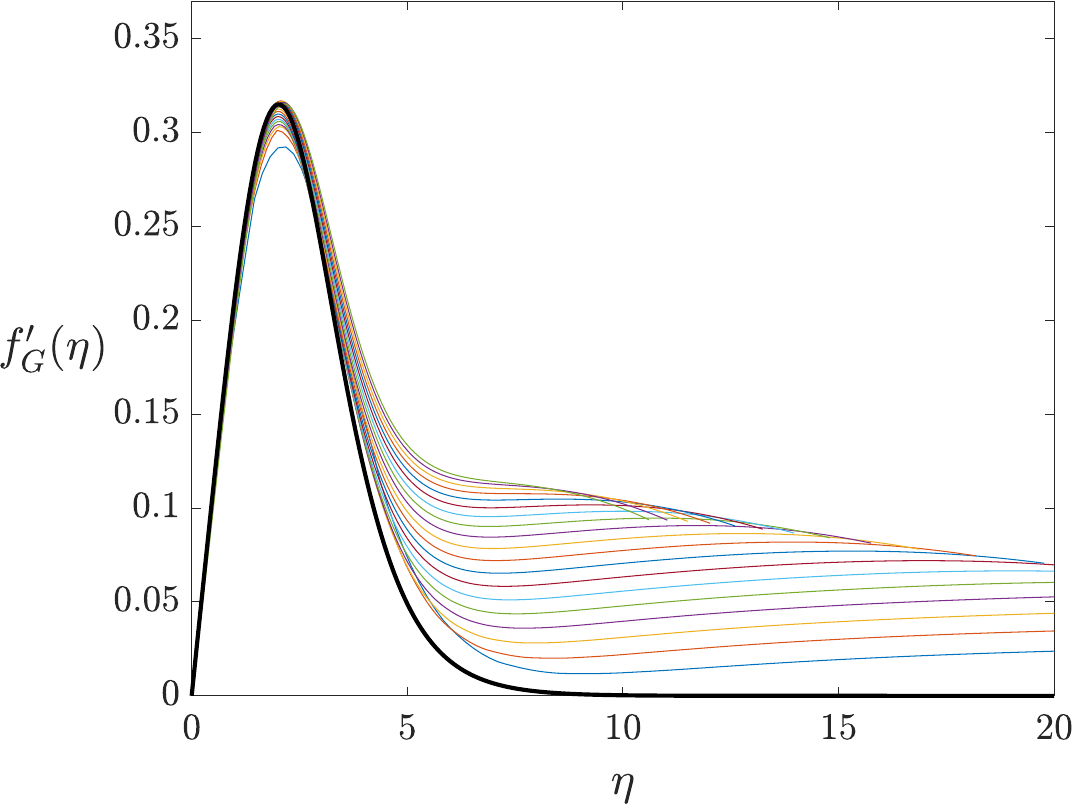}
\ (b)    \includegraphics*[width=0.47 \textwidth,  trim=0mm 0mm 0mm 0mm]{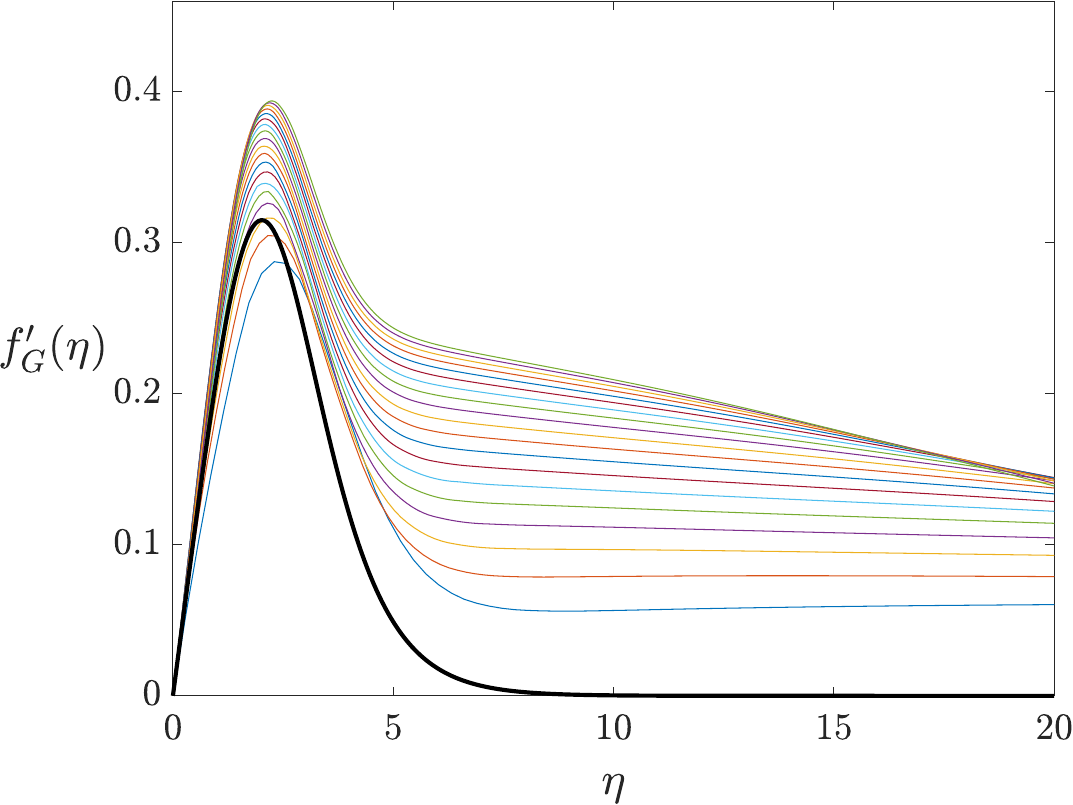}
}
\caption{Computed velocity profiles for $\tn{Re}=100$ (a) and
  $\tn{Re}=1000$ (b)  at locations $x=2,3,4,\dots , 20$;  the Glauert profile is shown in black, for comparison; 
a reasonable fit is provided  by  the choice  $\alpha=0.5$ [so $G=3/ (8\tn{Re})$] for $\eta \lesssim 6$; for larger values of $\eta$,  the profiles depart from the Glauert jet  because of the outer recirculating flow.}   
 \label{Fig_wall_jet_profile}
\end{figure}

Figure \ref{Fig_wall_jet_profile} shows computed profiles of $(2\nu
x/5G)^{1/2}u(x,y)$ (for $b=1/2,\, U=1$ and $\tn{Re}= 2bU/\nu=100$ (a) and
$1000$ (b)), at locations $x=2,3,4, \dots, 20$.  These do show reasonable convergence for $\eta\lesssim 6$, but divergence for greater values due to the `external' recirculating flow induced by the  remote semi-circular boundary,.  For the inner region (less influenced by this external flow), the profiles fit reasonably well with the choice  $\alpha=0.5$ [so $G=3/ (8\tn{Re})$] to the Glauert wall-jet profile $f'_G(\eta)$ shown by the black curve. Thus, identification of the flow as a Glauert wall jet is suggestive, although  the influence of the remote semi-circular boundary remains prominent.

\appendix
\section {Non-existence of half-space solution of the form $\psi = Q f(\theta)$}
\vskip 2mm
\noindent  With $ \tn{Re}=\varepsilon$, the Navier-Stokes equation admits solutions of the form $\psi = Q f(\theta)$ provided $f(\theta)$ satisfies the Jeffery-Hamel equation
\be\label{JH}
f''''(\theta) +4 f''(\theta) +\varepsilon f'(\theta)f''(\theta)=0\,.
\ee
For $0<\varepsilon \ll 1$, we may seek a solution of the form
\be
f(\theta)= f_{0}(\theta)+\varepsilon f_{1}(\theta)+\varepsilon^2 f_{2}(\theta)+\dots\,,
\ee
where $ f_{0}(\theta)= \sin^2{\theta}$, as obtained in eqn.~(\ref{b_to_zero}).
We then have successively
\bea
f_{1}''''(\theta) +4 f_{1}''(\theta) &=& -f_{0}'(\theta)f_{0}''(\theta)\,,\label{f1}\\
f_{2}''''(\theta) +4 f_{2}''(\theta) &=&  -f_{1}'(\theta)f_{0}''(\theta) -f_{0}'(\theta)f_{1}''(\theta)\,,\label{f2}
\eea
and so on. At each level, we must satisfy the conditions 
\be\label{bcs2}
f(0)=f(\pi)=f'(0)=f'(\pi)=0. 
\ee
The solution of (\ref{f1}) satisfying these conditions is $f_{1}(\theta)=(2\sin{2\theta}-\sin{4\theta})/96$ plus an arbitrary multiple of $\sin^2{\theta}$ which can be absorbed back into $f_{0}(\theta)$ with corresponding adjustment  of $Q$.
 The general solution of (\ref{f2}) is then
\be
f_{2}(\theta)=(24\,\theta\sin{2\theta}-90\cos{2\theta}-4\cos{4\theta}+\cos{6\theta})/4608 +c_{1}\cos{2\theta} +c_{2}\sin{2\theta}
+c_{3}\theta+c_{4}\,,
\ee
where $c_{1},c_{2},c_{3},c_{4}$ are the constants of integration. Here, we run into a difficulty, because $f'_{2}(0)=2c_{2}+c_{3}$, while  $f'_{2}(\pi)=2c_{2}+c_{3}+\pi/96$, so that it is impossible to satisfy both $f'_{2}(0)=0$ and $f'_{2}(\pi)=0$.
We must conclude that, for $0<\varepsilon\ll 1$, there is no non-trivial solution of (\ref{JH})  satisfying the boundary conditions (\ref{bcs2}).
Numerical investigation shows that this result  in fact holds true for all $\varepsilon>0$. 
The reason may be that the result (\ref{force_zero}) no longer holds when $\varepsilon>0$, so that a stokeslet contribution is inevitably present in the far field. The solution (\ref{b_to_zero}) of the biharmonic equation, valid when $\varepsilon=0$ can be extended to $\varepsilon>0$ only if this stokeslet contribution is somehow taken into consideration.

\section{Boundary layer on the sleeve at high Re and matching to wall jet}
 \vskip 2mm
\noindent For the situation considered in \S\ref{semi-circular}, when Re $=2bU/\nu\gg 1$ it is to be expected that a boundary layer will grow on the moving sleeve from the point $(-b, 0)$. On dimensional grounds and with standard boundary-layer scaling, the streamfunction is then given by 
$\psi(x,y)= [U\nu (x+b)]^{1/2} f_{B}(\eta)$ where  $\eta= y[U/\nu( x+b)]^{1/2}$, so that $u(x,y)=Uf'_{B}(\eta)=UF_{B}(\eta)$, say. This is just as for the Blasius boundary layer on a flat plate, but now the boundary conditions are different.  The equation for $f_{B}(\eta)$ is the usual Blasius equation,
\be
f_{B}'''+\thalf f_{B} f_{B}''=0,
\ee
but now with boundary conditions 
\be
f_{B}(0)=0,\quad  f_{B}'(0)=1, \quad f_{B}'(\infty)=0.
\ee
\begin{figure}
\begin{center}  
(a)\includegraphics*[width=0.35\textwidth,  trim=0mm 0mm 0mm 0mm]{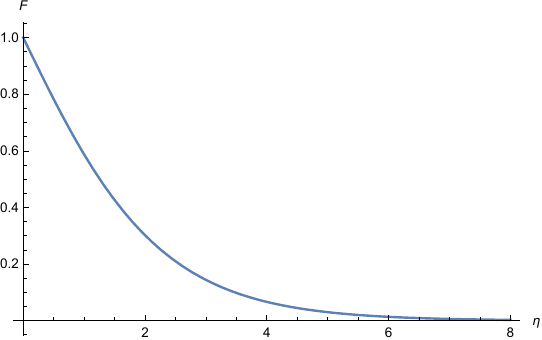} \qquad
(b)\includegraphics*[width=0.4\textwidth,  trim=0mm 0mm 0mm 0mm]{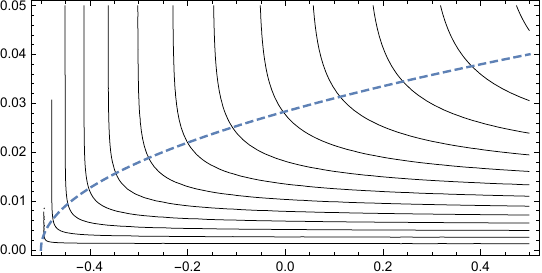} 
\end{center}
\caption{ (a) The velocity profile function $F_{B}(\eta)\equiv f'(\eta)$;  (b) streamlines $\psi(x,y)= [U\nu (x+b)]^{1/2} f_{B}(\eta)=$ const.~for $b=1/2,\,\,2Ub/\nu = 10^4$;  the dashed curve indicates the nature of entrainment across the virtual edge of the boundary layer.  }
\label{Fig_Blasius}
\end{figure}
Figure \ref{Fig_Blasius}(a) shows the computed function $F_{B}(\eta)\equiv f_{B}'(\eta)$, and figure \ref{Fig_Blasius}(b) shows streamlines $\psi(x,y)=$ const. for $b=\thalf,\, \tn{Re}=2Ub/\nu=10^4$.  The dashed line indicates the edge of the boundary layer, across which entrainment is evident.
\vskip 3mm
\noindent  {\emph {Matching to wall jet for $x>b$}}
 \vskip 2mm
\noindent For $x>b$, the no-slip condition applies on $y=0$, and we may anticipate that there is a transition to the wall jet described by Glauert (1956). This is characterised by invariance of the parameter $G$ that Glauert described as `the flux of exterior momentum flux':
\be
G=\int_{0}^{\infty}\left[u(x,y)\int_{y}^{\infty}u^{2}(x,y_{1})\tn{d}y_{1}\right]\tn{d}y\,.
\ee
With $\Delta$ the region $y_{1}>y>0$  in the $(y,\,y_{1})$ plane, this can be expressed alternatively as a single integral:
\be\label{G_def}
G=\iint_{\Delta} \frac{\partial \psi(x,y)}{\partial y} u(x,y_{1})^{2}\tn{d}y_{1}\tn{d}y
=\int_{0}^{\infty}\psi(x,y_{1}) u(x,y_{1})^{2}\tn{d}y_{1}\,.
\ee
[An independent proof that $\tn{d}G/\tn{d}x = 0$ is given below.]
Glauert's wall jet solution is then given by
\be
\psi (x,y)=(40\,G\nu x)^{1/4} f_{G}(\eta), \quad u(x,y)\equiv \partial\psi/\partial y= \left(5G/2\nu x \right)^{1/2}f'_{G}\,,
\ee
where $\eta=y\left(5G/32\nu ^{3}x^{3}\right)^{1/4}$, and 
\be
 f_{G}(\eta)=g^{2}(\eta)\quad \tn{with}\quad g'=\tthird(1-g^3),\quad g(0)=0.
\ee
We may estimate the relevant value of $G$ from the velocity profile at some suitably chosen position $x=\alpha b$, where $\alpha$, possibly dependent on Re, lies in the range $-1 \lesssim\alpha \lesssim1$.
Using the  similarity solution determined by (B\,1) and (B\,2) above, and with $\tn{Re}=2Ub/\nu$, this becomes
\be
G=\frac{2(1+\alpha)b^{2}U^{3}}{\tn{Re}}\int_{0}^{\infty}f_{B}(\eta)f'_{B}(\eta)^{2}\tn{d}\eta\,.
\ee
 The integral evaluates numerically to $\approx 0.5002$, so that
 \be
G \approx (1+\alpha) b^{2}U^{3}/\tn{Re}\,,
\ee
as stated in \S\ref{semi-circular} above.
 \vskip 3mm
\noindent  {\emph {Independent proof of the invariance of the Glauert integral $G$}}
 \vskip 2mm
\noindent  The boundary layer equation $u u_{x}+v u_{y}= \nu u_{yy}$ (with no external pressure gradient) may be written
\be\label{G1}
\psi_{y}\psi_{xy}-\psi_{x}\psi_{yy}=\nu u_{yy}\,.
\ee
Now
\be
\int_{0}^{\infty}\!\psi u_{yy}\,\tn{d}y=\int_{0}^{\infty}\!(\psi u_{y}-\thalf u^{2})_{y}\,\tn{d}y =\left[\psi u_{y}-\thalf u^{2}\right]_{0}^{\infty}=0\,,
\ee
using $\psi=0, u=0$ at $y=0$, and $u=0, u_{y}=0$ at $y=\infty$. It follows from (\ref{G1}) that
\be
\int_{0}^{\infty}\!\psi\psi_{y}\psi_{xy}\,\tn{d}y =\int_{0}^{\infty}\!\psi\psi_{x}\psi_{yy}\,\tn{d}y
 =\thalf\int_{0}^{\infty}\!\psi(\psi_{y}\psi_{xy}+\psi_{x}\psi_{yy})\tn{d}y =\thalf\int_{0}^{\infty}\!\psi(\psi_{x}\psi_{y})_{y}\,\tn{d}y\,.
\ee
Integrating the last term by parts and using the  boundary conditions again, we then have
\be\label{G2}
\int_{0}^{\infty}\!\psi  \psi_{y} \psi_{xy}\,\tn{d}y = -\thalf\int_{0}^{\infty} \! \psi_{x} \psi_{y}^{2}\, \tn{d}y\,. 
\ee
Now from (\ref{G_def}), $G(x)=\int_{0}^{\infty}\!\psi(x,y)\psi_{y}^{2}(x,y)\,\tn{d}y$ , so that using (\ref{G2}) we now have
\be
\frac{\tn{d}G(x)}{\tn{d} x}=\int_{0}^{\infty}\!(\psi_{x}\psi_{y}^2 +2\psi  \psi_{y} \psi_{xy})\tn{d}y 
=\int_{0}^{\infty}\!(\psi_{x}\psi_{y}^2 -\psi_{x}\psi_{y}^2)\tn{d}y=0\,,
\ee
so that $G$ is indeed invariant in the downstream direction.

\ \\
{\bf AI statement.} This work was done without using AI.

\end{document}